\documentclass[
 aps,
 pra,
 reprint,
 superscriptaddress,
 amsmath,amssymb,
 floatfix,
]{revtex4-2}

\usepackage{graphicx}
\usepackage{bm}
\usepackage{amsmath}
\usepackage{amssymb}
\usepackage{mathtools}
\usepackage{tikz}
\usetikzlibrary{fit,positioning,arrows.meta,decorations.pathreplacing}
\usepackage{hyperref}
\usepackage{xcolor}
\hypersetup{hidelinks}

\newcommand{\vx}{\hat{\mathbf{x}}}
\newcommand{\qhat}{\hat{q}}
\newcommand{\phat}{\hat{p}}
\newcommand{\ket}[1]{\lvert #1 \rangle}
\newcommand{\bra}[1]{\langle #1 \rvert}

\newcommand{\Sp}{\mathrm{Sp}}
\newcommand{\Zbb}{\mathbb{Z}}
\newcommand{\Rbb}{\mathbb{R}}
\newcommand{\code}{\mathcal{M}}
\newcommand{\Deff}{\Delta_{\mathrm{eff}}}
\newcommand{\UG}{\hat{U}_G}
\newcommand{\Mt}{\tilde{M}}
\newcommand{\diag}{\mathrm{diag}}

\makeatletter
\newcommand{\alsolabel}[1]{\ltx@label{#1}}
\makeatother
\newtheorem{theorem}{Theorem}
\newenvironment{proof}[1][Proof]%
  {\par\medskip\noindent\textit{#1.}\ }%
  {\hfill$\square$\par\medskip}
\newtheorem{proposition}{Proposition}
\newtheorem{lemma}{Lemma}

\begin{document}

\title{Preparing Gottesman--Kitaev--Preskill code states\texorpdfstring{\\}{ }enforcing only half of the stabilizers}

\author{Ha Cong Nguyen}
\affiliation{Institute for Quantum Computing Analytics (PGI-12), Forschungszentrum J\"ulich, 52425 J\"ulich, Germany}
\affiliation{D\'epartement d'informatique de l'ENS, ENS-PSL, CNRS, INRIA, 75005 Paris, France}

\author{Maxime M\'edevielle}
\affiliation{D\'epartement d'informatique de l'ENS, ENS-PSL, CNRS, INRIA, 75005 Paris, France}
\author{Francesco Arzani}
\affiliation{D\'epartement d'informatique de l'ENS, ENS-PSL, CNRS, INRIA, 75005 Paris, France}

\date{\today}

\begin{abstract}
Preparing Gottesman--Kitaev--Preskill (GKP) codewords requires non-Gaussian resources. We construct a Gaussian input
that approximately satisfies $n$ of the $2n$ stabilizer conditions of an $n$-mode GKP code. These conditions become
exact in the limit of infinite squeezing, so only the remaining $n$ conditions require modular quadrature
measurements. At finite squeezing, we compare this construction with a reference that measures all $2n$ generators
using GKP ancillae. Exact expressions separate the contribution of the Gaussian input from measurement back-action and
determine the input squeezing needed to match or exceed the stabilizer expectations of the reference protocol. We
evaluate this trade-off for square and hexagonal single-mode codes, an encoded Bell pair, and a three-mode encoded GHZ
state. In the multimode examples, the choice of Gaussian input also determines
whether the remaining measurements act on individual modes or couple several modes. We further
apply the construction to measurement-free Bell-state preparation using qubit--oscillator
interactions.
\end{abstract}
\maketitle

\section{Introduction}
\label{sec:intro}

Bosonic quantum error-correcting codes protect quantum information by encoding logical qudits in the
infinite-dimensional Hilbert space of an ensemble of harmonic
oscillators~\cite{gottesman_encoding_2001,michael_new_2016,grimsmo_quantum_2020,brady_advances_2024}. Among them, the
Gottesman--Kitaev--Preskill (GKP) code~\cite{gottesman_encoding_2001} occupies a special place: it corrects small
phase-space displacements, its logical Clifford group can be implemented through Gaussian transformations, and it has
been realized in superconducting circuits~\cite{campagne-ibarcq_quantum_2020}, where quantum error correction beyond
break-even has been demonstrated~\cite{sivak_real-time_2023,brock_quantum_2025}. Approximate GKP codewords have also
been realized in trapped
ions~\cite{fluhmann_encoding_2019,de_neeve_error_2022,matsos_robust_2024,matsos2024universal}, in propagating
light~\cite{konno_logical_2024} and, most recently, on an integrated photonic chip~\cite{larsen_integrated_2025}.
Combined with schemes for logical magic state
distillation~\cite{baragiola_all_2019,hosseinynejad_2026_realistic,david2026improvedgkpmagicstates}, those Gaussian
logical operations support universal encoded computation.

The preparation of high-quality encoded states, however, remains challenging. GKP codewords are highly non-Gaussian
states, and the multimode codes needed to protect against larger
displacements~\cite{vuillot_quantum_2019,conrad_gottesman-kitaev-preskill_2022,royer_encoding_2022,noh_fault-tolerant_2020,conrad_good_2024,lin_closest_2023-1}
are more demanding still, since the non-Gaussian resources required for their preparation grow with the number of
modes. Reducing these resources is therefore an important step towards the experimental realization of multimode
codes. Preparing a codeword amounts to imposing its stabilizer conditions. Depending on the system, this is done
through qubit-assisted phase estimation~\cite{travaglione_preparing_2002,terhal_encoding_2016,campagne-ibarcq_quantum_2020},
autonomous
stabilization~\cite{royer_stabilization_2020,de_neeve_error_2022,lachance-quirion_autonomous_2023,sellem_dissipative_2025,nathan_self_2025},
or measurements assisted by GKP
ancillae~\cite{gottesman_encoding_2001,glancy_error_2006,walshe_continuous-variable_2020}. An $n$-mode codeword is the joint
eigenstate of $2n$ independent commuting displacements, the generators of its stabilizer group, so a preparation from
vacuum must impose $2n$ conditions. This number does not increase when the GKP code is concatenated with a qubit
stabilizer code: the stabilizers of the qubit code are themselves displacements, and together with the GKP stabilizers
they are generated by $2n$ independent displacements. Measuring these $2n$ generators thus yields the complete
syndrome~\cite{conrad_gottesman-kitaev-preskill_2022,schmidt_quantum_2022}.

Our aim is to reduce the number of stabilizer conditions imposed by non-Gaussian operations, by delegating part of
the target symmetry to the preparation of an appropriate Gaussian state. This strategy generalizes an observation already present
in the original paper for the single-mode case~\cite{gottesman_encoding_2001}. GKP states are invariant under a set of
commuting phase-space displacements, and the zero-momentum eigenstate is already invariant under every position
displacement. It therefore satisfies one of the two stabilizer conditions of a single-mode GKP state. The
preparation proposed by Gottesman, Kitaev and Preskill starts from this state and imposes only the conjugate
condition. The same observation
underlies the measurement-free preparation of a grid state from a squeezed vacuum~\cite{hastrup_measurement-free_2021},
and photonic architectures in which squeezed states replace GKP states that a probabilistic source failed to
deliver~\cite{Bourassa2021blueprintscalable,tzitrin_fault-tolerant_2021}.

We extend this observation to every multimode GKP code (Sec.~\ref{sec:theory}), using the lattice description of GKP
codes~\cite{conrad_gottesman-kitaev-preskill_2022}. After an integer change of basis that brings the generator matrix
to a canonical form, the $2n$ generators split into two halves, each consisting of exponentials of $n$ mutually
commuting quadratures. The quadratures of one half can therefore be squeezed simultaneously: a passive network,
determined by the code lattice, maps the squeezed quadratures of $n$ equally squeezed vacua onto them. In the limit of
infinite squeezing, the resulting state satisfies the $n$ stabilizer conditions of this half, and modular measurements
of the other half complete the codeword (Theorem~\ref{thm:main}). We call this state the \emph{Gaussian input}, and
the conditions it supplies \emph{inherited}. The choice of inherited generators is not unique, and it controls the
weight of the generators left to measure, that is, the number of modes each GKP ancilla must couple to
(Sec.~\ref{sec:freedom}). The construction differs from the route of the original proposal, which prepares
single-mode codewords and then maps them onto the multimode code by a symplectic
transformation~\cite{gottesman_encoding_2001}. For concatenations with qubit Calderbank--Shor--Steane codes whose two
classical codes both have distance at least three, passive linear optics cannot map independent
rectangular single-mode grid states onto the codewords~\cite{schmidt_quantum_2022}. In our construction, the squeezing and the passive network act on vacuum before
any grid is formed, so the correlations between the modes can be supplied by the Gaussian input. The same Gaussian input can also be used
when a qubit, rather than GKP ancillae, imposes the remaining conditions (Sec.~\ref{sec:qubit}).

Replacing GKP ancillae by squeezing is motivated by the different cost of the two resources. Squeezing is a
Gaussian resource and can be generated without measurement or postselection, whereas each GKP ancilla is a
non-Gaussian state whose preparation requires a heralding measurement in optics or a qubit coupled to the
oscillator. A more strongly Gaussian squeezed input can therefore be
preferable if it reduces the number of GKP ancillae from $2n$ to $n$. At finite squeezing, however, the inherited conditions hold only
approximately: omitting a measurement replaces the accuracy supplied by its ancilla with that of the Gaussian input,
and the remaining measurements disturb the inherited conditions through their back-action. We study this trade-off in
detail (Sec.~\ref{sec:compare}). We model each remaining condition as a modular measurement assisted by a GKP ancilla
(Sec.~\ref{sec:prelim}). This is an idealization, since preparing the ancillae presupposes some other method, but it
keeps the comparison transparent: the number of measurements quantifies the cost of imposing the stabilizer
conditions, and the squeezing of each ancilla the precision of its measurement. In the reduced protocol, $n$ such
measurements act on the Gaussian input; the reference protocol starts from vacuum and measures all $2n$ generators
with ancillae of the same quality. Exact expressions for the stabilizer expectations of both protocols separate the
contribution of the Gaussian input from the measurement back-action, and determine how strongly the input must be
squeezed to match the reference. Section~\ref{sec:examples} evaluates this comparison for square and hexagonal
single-mode codes, an encoded Bell pair and a three-mode GHZ state. For the last two, it compares an entangled Gaussian
input followed by single-mode measurements with a product input followed by multimode measurements.

When a qubit imposes the remaining conditions, each condition requires one pulse sequence: several rounds of
qubit-controlled displacements and qubit rotations, after which the qubit is reset. In a single mode, such a sequence
splits a squeezed wave packet into a comb of peaks without measuring the
oscillator~\cite{hastrup_measurement-free_2021}. We extend this construction to several modes (Sec.~\ref{sec:qubit}).
For the ideal gates considered here, the pulses preserve the effective squeezing of every inherited stabilizer. Our
construction uses $n$ sequences, compared with $2n$ in the vacuum reference. For a Bell pair, the order of the
operations determines which correlations retain the input squeezing.

The relative cost of squeezing, GKP ancillae and pulse sequences depends on the platform. A rather different
approach, used above all in photonic platforms, never enforces the stabilizer conditions explicitly. It builds
resource states instead from a sequence of photon-number-resolving measurements, post-selection and conditional
Gaussian operations~\cite{su_conversion_2019,tzitrin_progress_2020,Bourassa2021blueprintscalable,larsen_integrated_2025},
or by breeding cat states~\cite{vasconcelos_all-optical_2010,weigand_generating_2018,konno_logical_2024}. These steps
are probabilistic, whereas squeezed light and passive optics are deterministic and already produce large cluster
states~\cite{larsen_deterministic_2019,asavanant_generation_2019}. Our results may be useful there as well, for the
preparation of stabilizer and magic states of multimode codes. One could prepare fixed single-mode resources and spend
them on single-mode stabilizer measurements that impose the remaining half of the conditions on a multimode Gaussian
input, and so reduce the depth of the preparation circuit.

In circuit QED, a transmon imposes the stabilizer conditions through conditional displacements of the
cavity~\cite{campagne-ibarcq_quantum_2020,eickbusch_fast_2022,sivak_real-time_2023}. A transmon error midway through
such a displacement can displace the cavity state by up to the full conditional displacement, an error on the scale of
the grid spacing~\cite{shi_fault-tolerant_2019}. Squeezing can be prepared with conditional displacements
alone~\cite{eickbusch_fast_2022} or with pumped couplers, which also mix cavities on beam
splitters~\cite{gao_programmable_2018,wang_efficient_2020,chapman_high-on-off-ratio_2023,lu_high-fidelity_2023}. In the
Bell example, a beam splitter can establish the correlations between the cavities before the transmon
creates the grids.

Trapped ions provide the same operations with different relative costs. The oscillators are motional modes of the ion crystal,
and squeezing can be generated by reservoir engineering~\cite{kienzler_quantum_2015}, by parametric modulation of the
trap~\cite{burd_quantum_2019}, or by optimized spin--motion interactions~\cite{matsos_robust_2024}. Spin-dependent
forces~\cite{leibfried_quantum_2003,haljan_spin-dependent_2005} provide the conditional displacements with which GKP
states have been prepared, stabilized and
manipulated~\cite{fluhmann_encoding_2019,de_neeve_error_2022,matsos_robust_2024,matsos2024universal}, and the motion
heats and dephases during these long force sequences~\cite{brownnutt_ion-trap_2015}. Whether fewer sequences reduce this exposure depends on the pulse durations and the time needed to
prepare the Gaussian input. Couplings between motional modes~\cite{gorman_two-mode_2014,toyoda_hong-ou-mandel_2015,hou_coherent_2024}
can act either on the squeezed inputs or on prepared grid states. The Bell experiment of
Ref.~\cite{fontbote-schmidt_error_2026} uses the latter order.

Section~\ref{sec:conclusions} discusses the resource savings, their experimental implications and the limits of our
comparison.

\section{Preliminaries}
\label{sec:prelim}

\subsection{Continuous-variable conventions}
\label{sec:cv}

We consider $n$ bosonic modes with quadratures $\qhat_j,\phat_j$ satisfying
$[\qhat_j,\phat_k]=i\delta_{jk}$ ($\hbar=1$), so that the vacuum has quadrature variance $1/2$. We
collect them in
$\vx=(\qhat_1,\dots,\qhat_n,\phat_1,\dots,\phat_n)^{\!\top}$ (\emph{qqpp} ordering), obeying
$[\hat x_j,\hat x_k]=iJ_{jk}$ with
\begin{equation}
J=\begin{pmatrix} 0 & I_n\\ -I_n & 0\end{pmatrix}.
\end{equation}
A Gaussian unitary $\UG$ acts on quadratures through a symplectic matrix $S\in\Sp(2n,\Rbb)$
($SJS^{\!\top}=J$) as $\UG^\dagger\vx\,\UG=S^{\!\top}\vx$, up to displacements, and every
$S\in\Sp(2n,\Rbb)$ is realized by some $\UG$ through the metaplectic
representation~\cite{arvind_real_1995,serafini_quantum_2017}. We write displacement operators as
\begin{align}
\label{eq:disp}
D(\bm\alpha)&=\exp\!\big(-i\sqrt{2\pi}\,\bm\alpha^{\!\top}J\vx\big),\notag\\
D^\dagger(\bm\alpha)\,\vx\,D(\bm\alpha)&=\vx+\sqrt{2\pi}\,\bm\alpha ,
\end{align}
so that $\bm\alpha\in\Rbb^{2n}$ measures displacements in units of $\sqrt{2\pi}$.

\subsection{GKP codes and their generator matrices}
\label{sec:gkp}

A single-mode square GKP qubit is the joint $+1$ eigenspace of the commuting stabilizers
$\hat S_q=e^{-2i\sqrt\pi\,\phat}$ and $\hat S_p=e^{\,2i\sqrt\pi\,\qhat}$, with the standard logical Pauli operators
$Z_L=e^{\,i\sqrt\pi\,\qhat}$ and $X_L=e^{-i\sqrt\pi\,\phat}$. Its computational basis states
$\ket{0_L}$ and $\ket{1_L}$ are combs of position eigenstates spaced by $2\sqrt\pi$, supported on
$2\sqrt\pi\Zbb$ and $2\sqrt\pi\Zbb+\sqrt\pi$ respectively; the conjugate basis states $\ket{\pm_L}$
are the same combs in momentum.

For an $n$-mode register we write $\hat S_q^{\,j}=e^{-2i\sqrt\pi\,\phat_j}$ and $\hat S_p^{\,j}=e^{\,2i\sqrt\pi\,\qhat_j}$ for the single-mode stabilizers. The superscript $j$ labels a mode, as in the figures. Powers of a stabilizer are written with parentheses. The logical Pauli operators are $X_j,Z_j$. Products such as $Z_1Z_2^{-1}$ or $X_1X_2X_3$ denote multimode displacements. Logical operators that differ by a code stabilizer act identically within the ideal code space but can have different expectations on approximate codewords. For example, $Z_1Z_2^{-1}=Z_1Z_2(\hat S_p^{\,2})^{-1}$ and $Z_1Z_2$ represent the same logical operation. We specify the displacement representative explicitly when evaluating finite-energy states.

Other standard Gaussian gates used throughout include the $\pi/2$ phase-space rotation $F$ (Fourier transform), the single-mode squeezer $S(r):\qhat\mapsto e^{-r}\qhat$, and the two-mode
$\mathrm{SUM}_{j\to k}=e^{-i\qhat_j\phat_k}$.

More generally, an $n$-mode GKP code $\code$ is specified by $2n$ independent commuting displacement generators. Their vectors form the rows $\bm\alpha_i^{\!\top}$ of a generator matrix $M\in\Rbb^{2n\times2n}$~\cite{conrad_gottesman-kitaev-preskill_2022,royer_encoding_2022}. With the convention of Eq.~\eqref{eq:disp}, these displacements commute when the symplectic Gram matrix $A=MJM^{\!\top}$ has integer entries. The lattice generated by the rows of $M$ is then called \emph{symplectically integral}.

Commutation of the stabilizer displacements does not imply commutation of the quadratures in their exponents. The displacements $D(\bm\alpha)$ and $D(\bm\alpha')$ commute when their symplectic product $\bm\alpha^{\!\top}J\bm\alpha'$ is an integer. The quadrature generators $\bm\alpha^{\!\top}J\vx$ and $\bm\alpha'^{\!\top}J\vx$ commute only when this product is zero. For example, the square-GKP stabilizers commute although they are generated by $\phat$ and $\qhat$. At finite squeezing, this distinction allows the measurement of one stabilizer to disturb another
(measurement back-action, Sec.~\ref{sec:tradeoff}).

The code dimension satisfies $d^2=\det A$. An integer change of basis $M\to RM$, with $R\in\mathrm{GL}(2n,\Zbb)$ and $\det R=\pm1$, leaves the lattice unchanged. Such a transformation can put the symplectic Gram matrix in the canonical form~\cite{gottesman_encoding_2001}
\begin{equation}
\label{eq:canonical}
M_\mathrm{can}JM_\mathrm{can}^{\!\top}=\begin{pmatrix} 0 & \mathsf D\\ -\mathsf D & 0\end{pmatrix},
\qquad \mathsf D=\diag(d_1,\dots,d_n),
\end{equation}
with $d_j$ positive integers. We denote the first $n$ rows of the resulting $M_\mathrm{can}$ by
$\bm\xi_1^{\!\top},\dots,\bm\xi_n^{\!\top}$ and the last $n$ by
$\bm\eta_1^{\!\top},\dots,\bm\eta_n^{\!\top}$, and call them \emph{position-type} and
\emph{momentum-type} generators respectively. Logical operators correspond to the symplectic dual
lattice modulo the code lattice~\cite{conrad_gottesman-kitaev-preskill_2022}.

A complete specification also assigns phases to the generators: $(\bm\alpha_i,\varphi_i)$ represents $e^{i\varphi_i}D(\bm\alpha_i)$. Under an integer change of basis, the phases transform according to the Weyl multiplication law~\cite{conrad_gottesman-kitaev-preskill_2022,royer_encoding_2022}. Products of generators can therefore carry signs, and the corresponding unphased displacements need not all have eigenvalue $+1$. We work with centered canonical generators of eigenvalue $+1$. Appendix~\ref{app:algorithm} specifies how to track the phases and restore the requested target eigenvalues.

To specify a particular encoded stabilizer state, we add a maximal commuting set of logical stabilizers with their chosen eigenvalues. The resulting target-state lattice again has a basis of $2n$ vectors. It defines a one-dimensional code space, so its canonical generator matrix is symplectic. This target-state basis fixes the logical state as well as the code space.

\subsection{Approximate GKP states and effective squeezing}
\label{sec:effsq}

Ideal GKP states are nonnormalizable distributions. We describe finite-energy approximations by superpositions of Gaussian peaks with a Gaussian envelope. Other regularizations, including Fock damping $e^{-\epsilon\hat n}$, agree to leading order after their parameters are matched~\cite{matsuura_equivalence_2020}.

We use $\Delta$ for the width of the Gaussian input and $\Delta_S$ for the individual peaks of the ancilla comb. Our width convention is $\psi(q)\propto e^{-q^2/(2\Delta^2)}$, so the corresponding Gaussian probability distribution has variance
\begin{equation}
\label{eq:var}
V=\tfrac12\Delta^2 .
\end{equation}
The vacuum has $\Delta=1$, and squeezing by $r$ gives $\Delta=e^{-r}$ along the squeezed quadrature. This convention follows Refs.~\cite{gottesman_encoding_2001,terhal_encoding_2016,duivenvoorden_single-mode_2017}. We refer to small $\Delta,\Delta_S$ as the \emph{well-squeezed regime}.

Each modular measurement uses an auxiliary GKP sensor state. We take this ancilla to be the finite-energy qunaught comb, with momentum wavefunction
\begin{equation}
\label{eq:sensor}
_p\langle p | \varnothing \rangle =\mathcal N_S\sum_{k\in\Zbb}e^{-\pi\Delta_S^2k^2}
\exp\!\Big[-\frac{(p-\sqrt{2\pi}\,k)^2}{2\Delta_S^2}\Big],
\end{equation}
where $\mathcal N_S$ normalizes the state. The peaks have spacing $\sqrt{2\pi}$, and their amplitudes decay under a Gaussian envelope. A qunaught carries no logical information. We denote its momentum wavefunction by $\phi(s)\equiv{}_p\langle s|\varnothing\rangle$ and use $\phi_j$ for the ancilla used in measurement $j$.

We quantify the magnitude of a stabilizer expectation through its \emph{effective squeezing}~\cite{duivenvoorden_single-mode_2017}. Writing $\hat S=D(\bm\alpha)=e^{\,i\bm\beta^{\!\top}\vx}$, the coefficient vector is $\bm\beta=\sqrt{2\pi}\,J\bm\alpha$. The displacement vector is $-J\bm\beta=\sqrt{2\pi}\,\bm\alpha$, whose length is $\lVert\bm\beta\rVert$. We define
\begin{equation}
\label{eq:effsq}
\big|\langle \hat S\rangle_\rho\big|=\exp\!\Big(-\tfrac12\lVert\bm\beta\rVert^2\,\Deff^2\Big),
\qquad
\Deff=\sqrt{\frac{-2\ln|\langle\hat S\rangle_\rho|}{\lVert\bm\beta\rVert^2}}.
\end{equation}
For a Gaussian state, $\Deff^2$ equals the variance of the normalized quadrature $\bm\beta^{\!\top}\vx/\lVert\bm\beta\rVert$. In particular, a Gaussian input of width $\Delta$ has $\Deff^2=\Delta^2/2$ along its squeezed quadrature. For a GKP state, effective squeezing describes the stabilizer expectation rather than the full quadrature variance. Its definition uses the magnitude of the expectation and does not specify the stabilizer phase.

We express squeezing in decibels relative to the vacuum variance $1/2$:
\begin{equation}
\label{eq:dB}
s_{\mathrm{dB}}=-10\log_{10}\!\big(2V\big).
\end{equation}
The Gaussian input and ancilla peak widths therefore correspond to $-10\log_{10}\Delta^2$ and $-10\log_{10}\Delta_S^2$, respectively. The output effective squeezing is $-10\log_{10}(2\Deff^2)$. A coherent state has $\Deff=1/\sqrt2$, corresponding to $0$~dB; an ideal stabilizer eigenstate has $\Deff=0$.

\subsection{Output loss}
\label{sec:loss}

We model output loss by a uniform zero-temperature attenuator applied to all data modes after preparation and feedforward. Both protocols undergo the same channel at the same point in the circuit. This model excludes ancilla loss, loss between preparation gates, and detector inefficiency.

A pure-loss channel of photon-number transmissivity $\tau\in[0,1]$ mixes each data mode with an
environmental vacuum mode on a beam splitter,
$\vx\mapsto\sqrt{\tau}\,\vx+\sqrt{1-\tau}\,\vx_E$, so that the loss fraction is $1-\tau$; note that $1\%$
loss means $\tau=0.99$, with the quadrature amplitude scaled by $\sqrt{0.99}$ rather than by $0.99$.
We denote the single-mode pure-loss channel by $\mathcal L_\tau$. Independent loss with the same transmissivity on all $n$ modes is described by $\mathcal L_\tau^{\otimes n}$.
Writing $\chi_\rho(\bm\beta)=\langle e^{\,i\bm\beta^{\!\top}\vx}\rangle_\rho$ for the characteristic
function~\cite{serafini_quantum_2017}, conjugating a displacement through the beam splitter and tracing out the environment in
vacuum gives the exact map
\begin{equation}
\label{eq:lossmap}
\chi_{\mathrm{out}}(\bm\beta)
=\exp\!\Big[-\tfrac{1-\tau}{4}\lVert\bm\beta\rVert^2\Big]\,
\chi_{\mathrm{in}}\!\big(\sqrt{\tau}\,\bm\beta\big),
\end{equation}
which contains two physically distinct effects: the exponential prefactor is added vacuum noise,
while attenuation contracts the argument at which the input characteristic function is evaluated.
Inserting Eq.~\eqref{eq:lossmap} into the definition~\eqref{eq:effsq} of the effective squeezing
gives, for $\tau>0$,
\begin{equation}
\label{eq:effsqloss}
\Deff^2[\rho_{\mathrm{out}};\bm\beta]
=\frac{1-\tau}{2}
+\tau\,\Deff^2\big[\rho_{\mathrm{in}};\sqrt{\tau}\,\bm\beta\big].
\end{equation}
The first term is the added vacuum noise. The second evaluates the input characteristic function at the rescaled argument $\sqrt{\tau}\,\bm\beta$, corresponding to a displacement shorter by a factor $\sqrt{\tau}$. This displacement is generally not a stabilizer. For a Gaussian state, $\Deff^2$ depends on the displacement direction but not its length.

\subsection{Siegel theta functions}
\label{sec:theta}

As shown below, expectation values of displacements on finite-energy code states are ratios of
Gaussian lattice sums, that is, ratios of Siegel theta functions
\begin{equation}
\label{eq:thetadef}
\theta(\bm z,\Omega)=\sum_{\bm n\in\Zbb^g}
\exp\!\big(i\pi\bm n^{\!\top}\Omega\bm n+2\pi i\,\bm n^{\!\top}\bm z\big),
\end{equation}
where the period matrix $\Omega$ is symmetric and has positive-definite imaginary part~\cite{conrad_gottesman-kitaev-preskill_2022,mumford_tata_1983}. For the ancilla comb in Eq.~\eqref{eq:sensor}, the expressions below use the same period matrix, independently of the code:
\begin{equation}
\label{eq:Omega2}
\Omega(\Delta_S)=i\begin{pmatrix}
\Delta_S^2+\tfrac1{2\Delta_S^2} & -\tfrac1{2\Delta_S^2}\\[3pt]
-\tfrac1{2\Delta_S^2} & \Delta_S^2+\tfrac1{2\Delta_S^2}\end{pmatrix} .
\end{equation}

\subsection{Modular-quadrature measurements}
\label{sec:gadget}

\begin{figure*}[t]
\centering
\includegraphics[width=\textwidth]{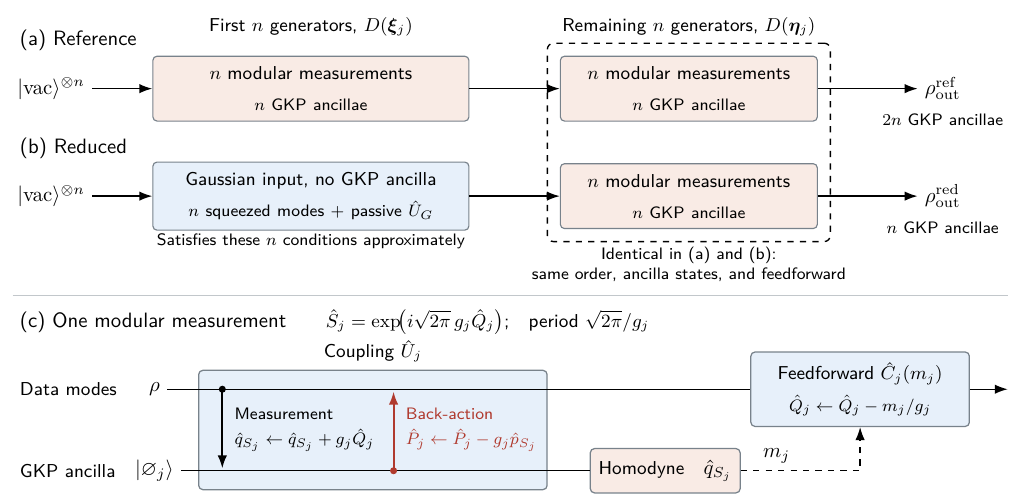}
\caption{\label{fig:routes}Reference and reduced preparation protocols.
(a) Starting from vacuum, the reference measures all $2n$ generators
using one GKP ancilla per measurement.
(b) A Gaussian input approximately satisfies $n$ stabilizer conditions.
The reduced protocol uses the last $n$ measurements of (a) with $n$ GKP ancillae.
(c) The coupling shifts the ancilla position by $g_j\hat Q_j$, which homodyne detection reads out,
and the conjugate data quadrature $\hat P_j$ by $-g_j\hat p_{S_j}$. This back-action leaves every
generator unchanged for an ideal ancilla, but adds a random displacement along $\hat P_j$ for a
finite-energy ancilla (Sec.~\ref{sec:tradeoff}). For homodyne outcome $m_j$,
feedforward shifts $\hat Q_j$ by $-m_j/g_j$.}
\end{figure*}

Both the reference and reduced protocols use the modular-measurement circuit shown in Fig.~\ref{fig:routes}(c). The data modes interact with a GKP ancilla, whose position is then measured by homodyne detection. The outcome determines a displacement applied to the data. Throughout, a modular measurement includes this feedforward correction. Let $\hat Q_j$ be a linear combination of data-mode quadratures and let $\hat P_j$ be its conjugate, $[\hat Q_j,\hat P_j]=i$. The stabilizer to be imposed is
\begin{equation}
\label{eq:stabQ}
\hat S_j=\exp\!\big(i\sqrt{2\pi}\,g_j\hat Q_j\big).
\end{equation}
Here $g_j>0$ sets the modular period $\sqrt{2\pi}/g_j$ and the required coupling strength. The measurement couples the data to an ancilla prepared in the comb
$\ket{\varnothing_j}$ of Eq.~\eqref{eq:sensor} through
\begin{equation}
\label{eq:coupling}
\hat U_j=\exp\!\big(-i g_j\hat Q_j\,\hat p_{S_j}\big),
\end{equation}
which shifts the ancilla position by $g_j\hat Q_j$. In the ideal-comb limit, the ancilla position has period $\sqrt{2\pi}$, so the readout determines $\hat Q_j$ modulo $\sqrt{2\pi}/g_j$. Finite ancilla squeezing gives finite measurement resolution. We measure the ancilla position, obtain an outcome $m_j$, and apply the feedforward displacement
\begin{equation}
\label{eq:feedforward}
\hat C_j(m_j)=\exp\!\Big(i\frac{m_j}{g_j}\hat P_j\Big).
\end{equation}
The resulting corrected Kraus operator acting on the data is
\begin{equation}
\label{eq:kraus}
\hat K_j(m_j)=\hat C_j(m_j)\,{}_{q_{S_j}}\!\bra{m_j}\hat U_j\ket{\varnothing_j}_{S_j}.
\end{equation}
Averaging over all outcomes gives the channel $\mathcal E_j(\rho)=\int dm_j\,\hat K_j(m_j)\rho\hat K_j^\dagger(m_j)$. In the ideal-comb limit $\Delta_S\to0$, the feedforward maps the result to the $+1$ eigenspace of $\hat S_j$. The choice of $\hat P_j$ specifies the feedforward. It need not be local even when the ancilla couples to a single mode.

We accept every homodyne outcome and apply its feedforward correction. For a sequence of $N$ measurements, the stabilizer expectation in the averaged output state is
\begin{equation}
\label{eq:averaged}
\overline{\langle\hat S\rangle}_{\rho_\mathrm{out}}
=\mathrm{Tr}\left[\hat S\,\mathcal{E}_N\circ\mathcal{E}_{N-1}\circ\cdots\circ\mathcal{E}_1\left(\rho\right)\right].
\end{equation}

We first average the complex expectation over all measurement outcomes and then take its magnitude and logarithm in Eq.~\eqref{eq:effsq}. This gives the effective squeezing of $\rho_{\mathrm{out}}$, which is generally mixed.

\section{Preparation from \texorpdfstring{$n$}{n} measurements}
\label{sec:theory}

\subsection{Single-mode square code}
\label{sec:square-warmup}

The single-mode construction of Ref.~\cite{gottesman_encoding_2001} starts from the ideal zero-momentum eigenstate $\ket{0}_p$. The target state $\ket{0_L}$ is the unique joint $+1$ eigenstate of $\hat S_q=e^{-2i\sqrt\pi\phat}$ and $Z_L=e^{i\sqrt\pi\qhat}$. Since $\ket{0}_p$ is invariant under translations generated by $\phat$, it already satisfies the $\hat S_q$ condition. Measuring $Z_L$ and applying feedforward imposes the remaining condition.

We use the circuit of Sec.~\ref{sec:gadget} with $\hat Q=\qhat$ and $g=1/\sqrt2$, coupling the data to an ideal ancilla comb through $\hat U=e^{-i\qhat\,\phat_S/\sqrt2}$. The comb period is $\sqrt{2\pi}$. A homodyne outcome $m$ therefore confines the data position to $\sqrt2\,m+2\sqrt\pi\,\Zbb$,
\begin{equation}
\label{eq:warmup}
\ket{\Psi(m)}\propto\sum_{k\in\Zbb}\ket{\sqrt2\,m+2\sqrt\pi\,k}_q ,
\end{equation}
and the feedforward correction $\hat C(m)=e^{i\sqrt2\,m\,\phat}$ gives $\ket{0_L}\propto\sum_k\ket{2\sqrt\pi\,k}_q$. At finite squeezing, the input is a momentum-squeezed vacuum and the ancilla is an approximate comb, so the two stabilizer conditions hold only approximately. Section~\ref{sec:square} calculates the resulting effective squeezing.

\subsection{General result}
\label{sec:main}

Let $M$ be a canonical generator matrix for an $n$-mode GKP code $\code$, with rows $\bm\xi_j^{\!\top}$ and $\bm\eta_j^{\!\top}$. In the centered convention of Sec.~\ref{sec:gkp}, every ideal codeword satisfies
\begin{equation}
\label{eq:stab}
e^{-i\sqrt{2\pi}\,\bm\eta_j^{\!\top}J\vx}\ket{\psi_L}
=e^{-i\sqrt{2\pi}\,\bm\xi_j^{\!\top}J\vx}\ket{\psi_L}=\ket{\psi_L},
\end{equation}
for $j=1,\dots,n$.
These conditions specify the code space. To select a particular encoded stabilizer state, we also include its chosen logical stabilizers in the target lattice before constructing $M$.

\begin{lemma}[Commutation]
\label{lem:comm}
With $M$ in the canonical form~\eqref{eq:canonical},
\begin{equation}
\label{eq:commutation}
[\bm\eta_j^{\!\top}J\vx,\ \bm\xi_k^{\!\top}J\vx]
=i\,\bm\eta_j^{\!\top}J\bm\xi_k=-i\,\delta_{jk}d_j,
\end{equation}
while $[\bm\eta_j^{\!\top}J\vx,\bm\eta_k^{\!\top}J\vx]=[\bm\xi_j^{\!\top}J\vx,\bm\xi_k^{\!\top}J\vx]=0$.
Thus $e^{-i\sqrt{2\pi}\bm\eta_j^{\!\top}J\vx}$ and $e^{-i\sqrt{2\pi}\bm\xi_k^{\!\top}J\vx}$
commute, the phase $2\pi d_j$ being a multiple of $2\pi$. Moreover,
$\bm\xi_j^{\!\top}J\vx/\sqrt{d_j}$ and $\bm\eta_j^{\!\top}J\vx/\sqrt{d_j}$ are the position and
momentum of an \emph{effective} mode.
\end{lemma}

The $n$ quadratures in the $\bm\xi$ stabilizers commute with one another. We construct a Gaussian input that squeezes these quadratures simultaneously. Their coefficient vectors span an $n$-dimensional subspace on which every symplectic product vanishes. Such a subspace is called a \emph{Lagrangian subspace}. The construction below aligns the squeezed momentum directions of the input with these quadratures.

\begin{theorem}[Reduced preparation]
\label{thm:main}
Write $\bm\beta_j=\sqrt{2\pi}\,J\bm\xi_j$, so that the position-type generators are $\hat S^{\xi}_j=e^{i\bm\beta_j^{\!\top}\vx}$. Then:

\emph{(i)} The position-type rows span a Lagrangian subspace
$\mathcal{W}=\mathrm{span}\{\bm\xi_1,\dots,\bm\xi_n\}\subset\Rbb^{2n}$, and for any orthonormal basis
$\{\bm w_1,\dots,\bm w_n\}$ of $\mathcal{W}$ the matrix
\begin{equation}
\label{eq:passive}
O=\big(\bm w_1,\dots,\bm w_n,\;-J\bm w_1,\dots,-J\bm w_n\big)^{\!\top}
\end{equation}
is orthogonal and symplectic.
Its last $n$ rows span $\mathcal{V}=J\mathcal{W}=\mathrm{span}\{\bm\beta_1,\dots,\bm\beta_n\}$.

\emph{(ii)} Let $\UG$ be the Gaussian unitary with symplectic matrix $O$, and let the Gaussian input
\begin{equation}
\label{eq:ansatz}
\ket{A^\Delta}=\UG\left(S(-r_\Delta)\ket{\mathrm{vac}}\right)^{\otimes n},\qquad r_\Delta=-\ln\Delta,
\end{equation}
be prepared by squeezing each input mode to width $\Delta$ in momentum and then applying $\UG$.
The ideal limit below refers to displacement expectations. The output covariance matrix is
\begin{equation}
\label{eq:SigmaA}
\Sigma_A=\frac{\Delta^2}{2}\,\Pi_{\mathcal{V}}+\frac{1}{2\Delta^2}\,(I-\Pi_{\mathcal{V}}),
\end{equation}
where $\Pi_{\mathcal{V}}$ projects onto $\mathcal{V}$.
Displacement expectations along the squeezed directions are
\begin{equation}
\label{eq:ansatzvalue}
\big\langle e^{\,i\bm\beta^{\!\top}\vx}\big\rangle_{A}
=\exp\!\Big(-\tfrac14\lVert\bm\beta\rVert^2\Delta^2\Big)
\qquad\text{for every }\bm\beta\in \mathcal{V} .
\end{equation}
In particular, taking $\bm\beta=\bm\beta_j$ shows that $n$ of the $2n$ conditions~\eqref{eq:stab} are satisfied in the limit $\Delta\to0$,
\begin{equation}
\label{eq:half}
\begin{aligned}
\big\langle e^{-i\sqrt{2\pi}\,\bm\xi_j^{\!\top}J\vx}\big\rangle_{A^\Delta}
&=e^{-\pi\lVert\bm\xi_j\rVert^2\Delta^2/2}\\
&\xrightarrow{\Delta\to 0}1,\qquad j=1,\dots,n .
\end{aligned}
\end{equation}

\emph{(iii)} In the ideal-squeezing limit, a codeword is obtained by measuring the remaining $n$ modular quadratures $\sqrt{2\pi}\,\bm\eta_j^{\!\top}J\vx \bmod 2\pi$ with ideal ancillae and applying the corresponding feedforward displacements.
\end{theorem}

\begin{proof}
\emph{(i)} $\bm\xi_i^{\!\top}J\bm\xi_j=0$ by Eq.~\eqref{eq:canonical}, so $\mathcal{W}$ is Lagrangian. Since
$J$ is orthogonal, $\{-J\bm w_j\}$ is orthonormal, and
$\bm w_i^{\!\top}(-J\bm w_j)=-\bm w_i^{\!\top}J\bm w_j=0$, so $O$ is orthogonal. Using
$J^{\!\top}J=I$, the four blocks of $OJO^{\!\top}$ are $\bm w_i^{\!\top}J\bm w_j=0$,
$\bm w_i^{\!\top}J(-J\bm w_j)=\delta_{ij}$, $(-J\bm w_i)^{\!\top}J\bm w_j=-\delta_{ij}$ and
$(-J\bm w_i)^{\!\top}J(-J\bm w_j)=\bm w_i^{\!\top}J\bm w_j=0$, i.e.\ $OJO^{\!\top}=J$, so $O$ is
symplectic. Finally $\mathcal{V}=J\mathcal{W}$ is Lagrangian as well, and
$\bm\beta_j=\sqrt{2\pi}\,J\bm\xi_j\in \mathcal{V}$.

\emph{(ii)} With $\Sigma_0=\diag\big(\tfrac{1}{2\Delta^2}I_n,\tfrac{\Delta^2}{2}I_n\big)$ the
covariance of $\left(S(-r_\Delta)\ket{\mathrm{vac}}\right)^{\otimes n}$, the Gaussian input has
$\Sigma_A=O^{\!\top}\Sigma_0O$; the last $n$ rows of $O$ span $\mathcal{V}$.
Then $\Pi_{\mathcal{V}}\bm\beta=\bm\beta$ for $\bm\beta\in \mathcal{V}$ gives $\bm\beta^{\!\top}\Sigma_A\bm\beta=\tfrac12\lVert\bm\beta\rVert^2\Delta^2$, and
Eq.~\eqref{eq:ansatzvalue} follows from the Gaussian characteristic function.

\emph{(iii)} The quadratures $\bm\eta_j^{\!\top}J\vx$ mutually commute by Lemma~\ref{lem:comm}, so
the $n$ modular quadratures $\sqrt{2\pi}\,\bm\eta_j^{\!\top}J\vx \bmod 2\pi$ can be measured jointly by modular measurements [Sec.~\ref{sec:gadget}, Fig.~\ref{fig:routes}(c)],
one GKP ancilla per $j$. Each measurement returns the
corresponding value and the outcome-dependent displacement of
Eq.~\eqref{eq:feedforward} maps the result onto the $+1$ eigenspace. By Eq.~\eqref{eq:commutation}
the feedforward for $j$ commutes with the conditions already imposed for $k\neq j$, so each measurement circuit
preserves the earlier outcomes. An inherited displacement shifts the ancilla readout by an integer
multiple of the ideal comb period [Eq.~\eqref{eq:canonical}]. This leaves the ideal ancilla invariant.
The feedforward is generated by an inherited quadrature and commutes with every inherited displacement.
Thus all $2n$ conditions hold after the last correction.
\end{proof}

For a specified logical stabilizer state we apply the theorem to
its full target lattice, including the logical conditions.
The first $n$ generators fix the squeezed subspace. The
support of each complementary generator determines which modes its
ancilla must couple to in the circuit of Fig.~\ref{fig:routes}(c).
Appendix~\ref{app:algorithm} gives the construction.

\subsection{Choice of Gaussian input and measured generators}
\label{sec:freedom}

Theorem~\ref{thm:main} leaves three choices: which $n$ conditions the Gaussian input supplies, which
Gaussian circuit prepares it, and which generators are measured.

\paragraph*{Choosing the inherited generators.}
The basis of the target lattice determines which $n$ conditions the Gaussian input supplies, since its
first $n$ rows fix $\mathcal V$ and $O$. Different choices can change how many modes each remaining
measurement acts on. Consider the encoded Bell pair $\ket{\Phi^+_L}$ with generators $X_1X_2$,
$Z_1Z_2^{-1}$, $\hat S_p^1$ and $\hat S_q^2$. A product of squeezed vacua can supply $\hat S_p^1$ and
$\hat S_q^2$, leaving $X_1X_2$ and $Z_1Z_2^{-1}$ for two measurements that each couple an ancilla to both
modes. Conversely, an entangled Gaussian input can supply the two two-mode conditions. Each remaining
measurement then couples its ancilla to a single mode, although the feedforward may still displace both
modes. Section~\ref{sec:bell} compares the two choices for the Bell pair, and Sec.~\ref{sec:ghz} for a
three-mode GHZ state.

\paragraph*{Choosing the Gaussian circuit.}
Different Gaussian circuits can satisfy the same inherited conditions in the ideal limit. One example is
the quadrature transformation $\vx\mapsto\Mt^{\!\top}\vx$ with
\begin{equation}
\label{eq:tildeM}
\Mt=\diag\!\big(\sqrt{\mathsf D^{-1}},\sqrt{\mathsf D^{-1}}\big)\,M .
\end{equation}
Equation~\eqref{eq:canonical} makes $\Mt$ symplectic, so a Gaussian unitary can implement it, for
example through a Bloch--Messiah decomposition~\cite{arvind_real_1995,serafini_quantum_2017}. The first
$n$ rows of $\Mt$ are orthogonal to every $\bm\beta_j$, so $\Mt\bm\beta_j$ has only momentum components,
and applying this transformation to $\ket{0}_p^{\otimes n}$ also satisfies the inherited conditions.
Another example applies, before $\UG$, a Gaussian unitary $\hat V_G$ with
$\hat V_G^\dagger\hat{\bm p}\hat V_G=L_p\hat{\bm p}$. Conjugation by $\UG$ takes each inherited exponent
to a linear combination of momenta, which $\hat V_G$ maps to another such combination, so the ideal
conditions are preserved.

At finite squeezing, these circuits generally prepare different Gaussian states. The passive network $O$
adds no squeezing, so $\Delta$ specifies the common width supplied by the input squeezers, and the
expectation value in Eq.~\eqref{eq:ansatzvalue} depends on the generator only through
$\lVert\bm\beta\rVert^2$. A different circuit can give unequal variances along the inherited directions;
the expectation value is then $e^{-\bm\beta^{\!\top}\Sigma\bm\beta/2}$, with $\Sigma$ the covariance it
prepares. Such a circuit may improve some generators at the expense of others or require additional
squeezing. We use equally squeezed inputs followed by a passive network, so that a single input
squeezing characterizes every code, although this may be suboptimal in certain settings. The choice
matters at finite squeezing: for the hexagonal code, applying $\Mt^{\!\top}$ instead of the passive
network would remove the advantage of the reduced protocol at equal widths (Sec.~\ref{sec:hex}).

\paragraph*{Choosing the complementary generators.}
For a fixed Gaussian input, the measured generators are not unique either. For a target state
($d_j=1$), the replacement
\begin{equation}
\bm\eta'_j=\bm\eta_j+\sum_k R_{jk}\bm\xi_k,\qquad
R=R^{\!\top}\in\Zbb^{n\times n}
\label{eq:complement}
\end{equation}
preserves Eq.~\eqref{eq:canonical}: the symmetry of $R$ cancels the two cross terms in
$\bm\eta'_i{}^{\!\top}J\bm\eta'_j$, and $\bm\xi_i^{\!\top}J\bm\eta'_j=\bm\xi_i^{\!\top}J\bm\eta_j$.
The symplectic products between inherited and measured generators, which set how the measurements
disturb the inherited generators (Sec.~\ref{sec:tradeoff}), are therefore unchanged, and the inherited
generators keep the same output effective squeezing. The replacement can, however, change which modes
each ancilla addresses. Whether every multimode code admits a basis in which each measured generator
acts on only a few modes remains open. The basis change also changes the generator phases, which a
final displacement restores (Appendix~\ref{app:algorithm}).

\section{Comparison with the reference procedure}
\label{sec:compare}

We now determine how much Gaussian squeezing is needed to replace the
first $n$ measurements.
The answer depends on the comparison. To match the reference, the
input need only reproduce what those measurements supplied. To
reach a prescribed output squeezing, it must also allow for the
back-action of later measurements. We treat both questions before
output loss, for the equally squeezed inputs of
Theorem~\ref{thm:main}.

\subsection{The reference \texorpdfstring{$2n$}{2n}-measurement protocol}
\label{sec:reference}

For each reduced protocol, the reference starts from vacuum
and measures the $n$ inherited generators $D(\bm\xi_j)$.
It then measures the $n$ complementary generators $D(\bm\eta_j)$
in the same order and with the same ancilla states, couplings, homodyne
readout and corrections as in the reduced protocol
[Fig.~\ref{fig:routes}]. For the square-code $\ket{0_L}$ it measures
$\hat S_q$ first and $Z_L$ second. At fixed generator basis and
order the only variable of the reference is the ancilla width
$\Delta_S$.

Immediately after a modular measurement and its feedforward correction, the measured stabilizer has the outcome-averaged expectation (Appendix~\ref{app:same})

\begin{equation}
\label{eq:same}
\overline{\langle\hat S_j\rangle}
=\frac{\displaystyle\int ds\;\phi_j^*(s)\,\phi_j\!\Big(s+\sqrt{2\pi}\Big)}
{\displaystyle\int ds\;|\phi_j(s)|^2}\,,
\end{equation}
a one-period overlap of the ancilla wavefunction. This result is
independent of the data after averaging over all outcomes.
Conditioning on a particular outcome can retain input dependence.
The final measurements preserve one another's expectations, so
the two protocols agree on all $n$ directly measured generators.

\subsection{Measurement back-action and output effective squeezing}
\label{sec:tradeoff}

In both protocols, each of the final $n$ measurements reads out a quadrature conjugate to that of at
least one inherited generator. At finite squeezing, it then lowers the effective squeezing of that
generator, although the two generators commute. Figure~\ref{fig:routes}(c) shows why. The coupling
shifts the ancilla position by $g_j\hat Q_j$, and the feedforward shifts $\hat Q_j$ by $-m_j/g_j$. In
the Heisenberg picture and averaged over the homodyne outcomes, these shifts replace the measured
quadrature by the initial ancilla position, $\hat Q_j\to-\hat q_{S_j}/g_j$, so the measured generator
$\hat S_j$ acquires the expectation value of the ancilla stabilizer $e^{-i\sqrt{2\pi}\,\hat q_{S_j}}$,
independently of the input state. The coupling also shifts the conjugate data quadrature,
$\hat P_j\to\hat P_j-g_j\hat p_{S_j}$; this reciprocal shift is the measurement back-action. For an
ideal comb, $\hat p_{S_j}$ takes only the values $\sqrt{2\pi}\,k$ with $k\in\Zbb$, so the shift is the
displacement $\hat S_j^{-k}$, which leaves every generator unchanged. A finite-energy comb has peaks of
width $\Delta_S$, so the shift also contains a small random displacement along $\hat P_j$, which lowers
the effective squeezing of every generator whose exponent does not commute with $\hat Q_j$.

\paragraph*{Ancilla factors.}
Both effects are thus set by the ancilla alone, through the expectation values of its two stabilizers.
With the comb spacing $L=\sqrt{2\pi}$, the momentum wavefunction $\phi$ of the comb and an integer $\ell$,
we write
\begin{align}
\label{eq:Hellfactor}
\mathsf{M}_1(\Delta_S)
&=\bra{\varnothing}e^{-iL\hat q_S}\ket{\varnothing}
=\frac{\int ds\,\phi^*(s)\phi(s+L)}
        {\int ds\,|\phi(s)|^2},\\
\label{eq:Gfactor}
B_\ell(\Delta_S)
&=\bra{\varnothing}e^{i\ell L\hat p_S}\ket{\varnothing}
=\frac{\int ds\,|\phi(s)|^2e^{i\ell Ls}}
        {\int ds\,|\phi(s)|^2}.
\end{align}
The direct-measurement factor $\mathsf{M}_1$ is the expectation value that a measured generator
acquires from its ancilla, the one-period overlap of Eq.~\eqref{eq:same}. The back-action factor
$B_\ell$ describes the random displacement. Write $\hat S_a=e^{i\bm\beta_a^{\!\top}\vx}$, $a=1,\dots,n$,
for the generators that both protocols measure last, and $\hat S=e^{i\bm\beta_S^{\!\top}\vx}$ for an
inherited generator. Their normalized symplectic product
$\ell_{S,a}=\bm\beta_S^{\!\top}J\bm\beta_a/2\pi$ is an integer, because the two generators commute,
and it vanishes when their exponents commute. The coupling of measurement $a$ multiplies $\hat S$ by
$e^{i\ell_{S,a}L\hat p_{S_a}}$ [Eq.~\eqref{eq:backactionHeis}]. This factor equals one on an ideal
comb; averaged over a finite-energy comb, it multiplies $\langle\hat S\rangle$ by $B_{\ell_{S,a}}$.
In particular, $B_0=1$. At high squeezing,
\begin{equation}
\label{eq:HGasympt}
\mathsf{M}_1,\,B_1=e^{-\pi\Delta_S^2/2}
\big[1+O(e^{-\pi/(2\Delta_S^2)})\big],
\end{equation}
and $B_\ell$ has the leading form $e^{-\pi\ell^2\Delta_S^2/2}$. To leading order, the ancilla
therefore has the same effective squeezing, $-10\log_{10}\Delta_S^2$~dB, in both quadratures. At
finite energy, $\mathsf{M}_1$ and $B_1$ differ, so the exact expressions keep both.
Appendix~\ref{app:same} gives their theta-function forms, which are reduced in
Appendix~\ref{app:theta}.

\paragraph*{Outcome-averaged expectation values.}
The two protocols differ only in how an inherited generator acquires its initial expectation value:
from the Gaussian input in the reduced protocol, and from its own measurement, as $\mathsf{M}_1$, in
the reference. The final measurements then multiply both values by the same back-action factors.

\begin{proposition}[Averaged expectation values]
\label{prop:budget}
Let $\hat S$ be an inherited basis generator. Suppose that the exponents within each group,
inherited or measured, commute with one another, and that each feedforward correction is generated
by quadratures of the other group and shifts only its own measured quadrature. Then, before output
loss, each measured generator has the outcome-averaged expectation value
$\overline{\langle\hat S_a\rangle}=\mathsf{M}_1(\Delta_S)$ in both protocols, and the inherited
generator has
\begin{equation}
\label{eq:inherited}
\begin{aligned}
\overline{\langle\hat S\rangle}_{\rm red}
&=\exp\!\Big(-\tfrac14\lVert\bm\beta_S\rVert^2\Delta^2\Big)\,\Pi_S,\\
\overline{\langle\hat S\rangle}_{\rm ref}
&=\mathsf{M}_1(\Delta_S)\,\Pi_S,
\qquad
\Pi_S=\prod_{a=1}^{n}B_{\ell_{S,a}}(\Delta_S).
\end{aligned}
\end{equation}
Let $\nu=\sum_a\ell_{S,a}^2$; when every $|\ell_{S,a}|\le1$, $\Pi_S=B_1^\nu$. As $\Delta_S\to0$, up to corrections of relative order $e^{-\pi/(2\Delta_S^2)}$ in the expectation values,
\begin{equation}
\label{eq:budget}
\begin{aligned}
\Deff^2\big[\hat S\big]_{\rm red}&=\tfrac12\Delta^2+\nu\,\frac{\pi\Delta_S^2}{\lVert\bm\beta_S\rVert^2},\\
\Deff^2\big[\hat S\big]_{\rm ref}&=(\nu+1)\,\frac{\pi\Delta_S^2}{\lVert\bm\beta_S\rVert^2}.
\end{aligned}
\end{equation}
\end{proposition}

Appendix~\ref{app:same} constructs feedforward corrections with these properties and gives the proof.

\paragraph*{Matching the reference.}
The common factor $\Pi_S$ is positive for the comb of Eq.~\eqref{eq:sensor} and cancels in the comparison. The reduced protocol has better effective squeezing for the inherited generator precisely when
\begin{equation}
\label{eq:exactcrossover}
\exp\!\Big(-\tfrac14\lVert\bm\beta_S\rVert^2\Delta^2\Big)>\mathsf{M}_1(\Delta_S),
\end{equation}
or, to leading order,
\begin{equation}
\label{eq:crossover}
\Delta^2<\frac{2\pi}{\lVert\bm\beta_S\rVert^2}\,\Delta_S^2 .
\end{equation}
Thus the \emph{longest inherited displacement} sets the common
input squeezing needed to meet or exceed the reference on every
basis generator. This conclusion uses the same ancilla width and
the same final measurements in each comparison. The reference
itself changes when the groups are exchanged. For $\nu=1$ at equal input and ancilla
widths, Eq.~\eqref{eq:budget} gives the difference in output effective squeezing, reduced
minus reference, as $10\log_{10}[4\pi/(\lVert\bm\beta_S\rVert^2+2\pi)]$~dB.
Appendix~\ref{app:same} bounds the gain in output squeezing.

\paragraph*{A fixed output target.}
Matching the reference is a relative criterion: each choice of inherited generators is compared with
its own reference, and the back-action cancels. To compare different choices, we instead require every
generator to reach a common effective squeezing of $s_\star$~dB, that is, an effective variance
$\Deff^2\le V_\star$ with $2V_\star=10^{-s_\star/10}$. The back-action then remains. By
Eqs.~\eqref{eq:effsq} and~\eqref{eq:inherited}, the effective variance of an inherited generator is
the input variance plus a back-action term, and the target requires
\begin{equation}
\label{eq:target}
\Deff^2\big[\hat S\big]_{\rm red}
=\frac{\Delta^2}{2}-\frac{2\ln\Pi_S}{\lVert\bm\beta_S\rVert^2}\le V_\star .
\end{equation}
The input squeezing must leave room for the back-action. If the back-action term alone exceeds
$V_\star$, no input squeezing reaches the target. To leading order this term is
$\nu\pi\Delta_S^2/\lVert\bm\beta_S\rVert^2$, which is largest for short inherited displacements,
whereas Eq.~\eqref{eq:crossover} makes short displacements the easiest to match. The two criteria can
therefore favor different choices of inherited generators, as the Bell pair shows in
Sec.~\ref{sec:bell}. The measured generators reach the target when
$-2\ln\mathsf{M}_1/\lVert\bm\beta_a\rVert^2\le V_\star$, a condition on the ancillae alone.

\paragraph*{Square code.} For the square-code state $\ket{0_L}$ (Sec.~\ref{sec:square-warmup}), the
momentum-squeezed input supplies $\hat S_q$, with $\lVert\bm\beta_{S_q}\rVert^2=4\pi$, and the reduced
protocol measures $Z_L$, with $\ell_{S_q,Z}=1$. The $Z_L$ coupling shifts the data momentum by multiples
of $\sqrt\pi$, which preserve $\hat S_q$, plus a small random part, which reduces its expectation value
by $B_1$. Proposition~\ref{prop:budget} gives
\begin{equation}
\label{eq:sqnew}\alsolabel{eq:sqref}\alsolabel{eq:sqZ}
\begin{gathered}
\overline{\langle\hat S_q\rangle}_{\rm red}=e^{-\pi\Delta^2}B_1,\qquad
\overline{\langle\hat S_q\rangle}_{\rm ref}=\mathsf{M}_1B_1,\\
\overline{\langle Z_L\rangle}_{\rm red}
=\overline{\langle Z_L\rangle}_{\rm ref}=\mathsf{M}_1.
\end{gathered}
\end{equation}

\section{Results for selected code states}
\label{sec:examples}
\begingroup\raggedbottom

For the square and hexagonal codes, the length of the inherited displacement determines
how much Gaussian squeezing is needed to match the reference. For the Bell and GHZ states,
we compare two ways to establish the correlations, through the Gaussian input or through
collective measurements. The Bell example also lets us compare both circuits at the same output target.
All expectations in this section are averaged over measurement outcomes as in
Eq.~\eqref{eq:averaged}. The formulas use the exact ancilla factors $\mathsf{M}_1$ and $B_1$
of Eqs.~\eqref{eq:Hellfactor} and~\eqref{eq:Gfactor}; leading-order approximations are
identified explicitly.

\subsection{Single-mode square code}
\label{sec:square}

A momentum-squeezed vacuum supplies the $\hat S_q$ condition for the logical state
$\ket{0_L}$, leaving only $Z_L$ to be measured. The reference instead measures
$\hat S_q$ and then $Z_L$, starting from vacuum. For an input of width $\Delta$,
the inherited expectation is $e^{-\pi\Delta^2}$.
The normalized symplectic product of the two generators is $\ell_{S_q,Z}=1$.
The $Z_L$ measurement therefore multiplies the $\hat S_q$ expectation by $B_1$
in both protocols. Proposition~\ref{prop:budget} gives the output expectation values in Eq.~\eqref{eq:sqnew}.
The reduced protocol has the larger $\hat S_q$ expectation when
$e^{-\pi\Delta^2}>\mathsf{M}_1$, or $\Delta^2<\Delta_S^2/2$ to leading order, so the input
needs about $3.01$~dB more squeezing than the ancilla.
At equal input and ancilla widths, its output effective squeezing is therefore
lower than the reference by approximately $1.76$~dB
[Fig.~\ref{fig:single}(a),(b)]. The exact reference factor is $\mathsf{M}_1B_1$, as in
Eq.~\eqref{eq:sqref}. Equation~\eqref{eq:HGasympt} lets $\mathsf{M}_1$ be replaced by
$B_1$ to leading order, giving $B_1^2$.

\begin{figure*}[t]
\centering
\includegraphics[width=0.95\linewidth]{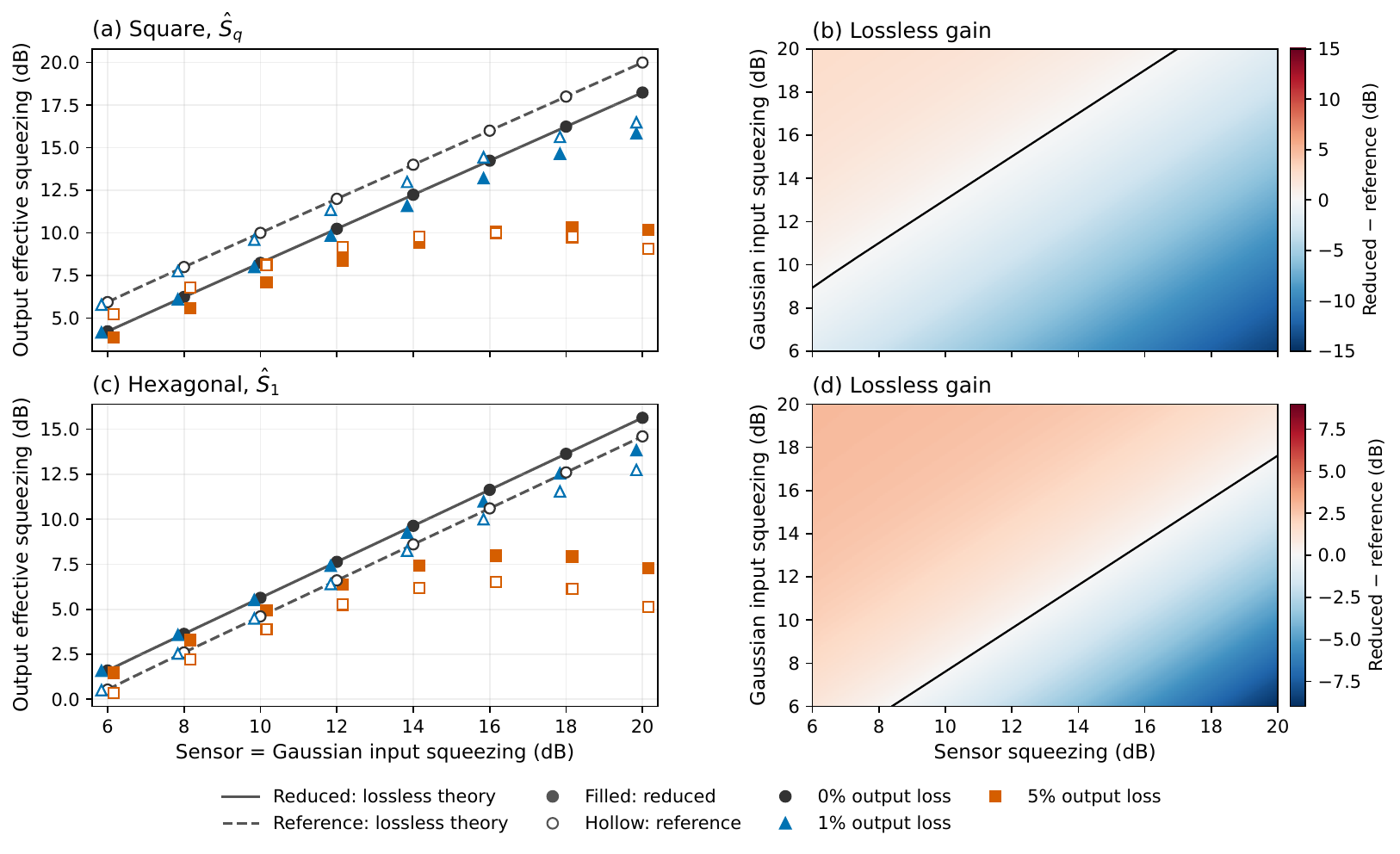}
\caption{\label{fig:single}Output effective squeezing for the inherited stabilizer
of the square code (top) and hexagonal code (bottom), using one ancilla in the reduced
protocol and two in the reference. (a),(c) Equal Gaussian-input and ancilla widths,
$\Delta=\Delta_S$, with uniform loss after preparation. Markers are slightly offset
horizontally to separate overlapping values. (b),(d) Lossless squeezing difference,
reduced minus reference; black contours mark equality. The lossless results use
the exact ancilla factors. At equal widths without loss, the reduced protocol gives
lower squeezing for the square code and higher squeezing for the hexagonal code.}
\end{figure*}

This disadvantage depends on the chosen inherited generator. A position-squeezed
input can instead supply $Z_L$, followed by a measurement of $\hat S_q$.
Because $\lVert\bm\beta_Z\rVert^2=\pi$, compared with $4\pi$ for $\hat S_q$,
the leading crossover with the corresponding reference becomes
$\Delta^2<2\Delta_S^2$. Thus either sign of the squeezing difference is possible
for the same logical state. Figure~\ref{fig:single} uses the momentum-squeezed input.

\subsection{Single-mode hexagonal code}
\label{sec:hex}

For the hexagonal logical $\ket{+_L}$ state, a momentum-squeezed input supplies
\begin{equation}
\hat S_1\equiv X_L=e^{-i\sqrt{2\pi/\sqrt3}\,\phat},
\end{equation}
and the reduced protocol measures
\begin{equation}
\hat S_2=e^{i\sqrt{2\pi/\sqrt3}\,(\phat+\sqrt3\,\qhat)}.
\end{equation}
The reference measures $\hat S_1$ before $\hat S_2$.
Writing $c=\sqrt{2\pi/\sqrt3}$, their coefficient vectors are
$\bm\beta_1=(0,-c)^{\!\top}$ and $\bm\beta_2=(\sqrt3c,c)^{\!\top}$, with
\begin{equation}
\ell_{1,2}=\frac{\bm\beta_1^{\!\top}J\bm\beta_2}{2\pi}=1.
\end{equation}
As in the square code, the final measurement contributes one factor $B_1$ to
the inherited expectation. The shorter inherited displacement,
$\lVert\bm\beta_1\rVert^2=2\pi/\sqrt3$, gives
\begin{align}
\label{eq:hexnew}
\overline{\langle\hat S_1\rangle}_{\rm red}
&=e^{-\pi\Delta^2/(2\sqrt3)}B_1,\\
\label{eq:hexS2}
\overline{\langle\hat S_2\rangle}_{\rm red}
&=\overline{\langle\hat S_2\rangle}_{\rm ref}=\mathsf{M}_1,
\end{align}
whereas
\begin{equation}
\label{eq:hexref}
\overline{\langle\hat S_1\rangle}_{\rm ref}=\mathsf{M}_1B_1.
\end{equation}
The common back-action factor cancels in the comparison. The reduced protocol
has the larger inherited expectation when
\begin{equation}
\label{eq:hexcross}
e^{-\pi\Delta^2/(2\sqrt3)}>\mathsf{M}_1(\Delta_S),
\end{equation}
or $\Delta^2<\sqrt3\,\Delta_S^2$ to leading order, so the input can be about $2.39$~dB
less squeezed than the ancilla.
At equal widths, this gives approximately $1.03$~dB more output effective squeezing
with one ancilla instead of two [Fig.~\ref{fig:single}(c),(d)].
As for the square code, the choice of inherited generator matters. A position-squeezed input can instead supply
$\hat S_1\hat S_2=-e^{i\sqrt{2\pi\sqrt3}\,\qhat}$, which requires a phase correction
(Appendix~\ref{app:algorithm}) and gives the stricter condition $\Delta^2<\Delta_S^2/\sqrt3$.
These results use a momentum-squeezed vacuum directly, which is the passive construction of
Theorem~\ref{thm:main} with $O=I$ [Eq.~\eqref{eq:passive}]. Preparing the Gaussian input with the full
quadrature map $\Mt^{\!\top}$ [Eq.~\eqref{eq:tildeM}] would give a different finite-energy state. For
this code,
\begin{equation}
M=\begin{pmatrix}3^{-1/4}&0\\-3^{-1/4}&3^{1/4}\end{pmatrix},
\qquad \det M=1,
\end{equation}
so $\Mt=M$. Applying $\Mt^{\!\top}$ to an input of the same width gives
$\mathrm{Var}(\phat)=\sqrt3\,\Delta^2/2$ and
$\overline{\langle\hat S_1\rangle}_{\rm red}=e^{-\pi\Delta^2/2}B_1$ instead of Eq.~\eqref{eq:hexnew}.
The leading advantage at equal widths would then vanish.
\paragraph*{Effect of output loss.}
Output loss limits the squeezing attainable with either protocol and can change
which one has the larger stabilizer expectation.
Figure~\ref{fig:single}(a),(c) compares equal input and ancilla widths with
$0$, $1$, and $5\%$ output loss, applied after all measurements and feedforward.
At $5\%$ loss, the plotted curves reach their maxima near $16$--$18$~dB of input and ancilla
squeezing; further squeezing reduces the output effective squeezing. At $1\%$ loss the
curves are still rising at the largest squeezing we compute, so the turnover moves beyond
the plotted range as the loss decreases. Section~\ref{sec:bell} explains why more squeezing
can lower the output.
Equation~\eqref{eq:effsqloss} separates the added vacuum noise,
which gives $\Deff^2\ge(1-\tau)/2$, from the contraction of the displacement
argument. Both effects enter these results.

At $20$~dB of input and ancilla squeezing, the square-code difference in output effective
squeezing (reduced minus reference) changes from
$-1.76$~dB without loss to $-0.65$~dB at $1\%$ loss and $+1.09$~dB at $5\%$ loss.
For the hexagonal code, the difference increases from $1.03$~dB without loss to
$1.09$~dB at $1\%$ and $2.14$~dB at $5\%$ loss. Thus, for these settings, the reduced protocol retains an
advantage in ancilla count and can also give the larger output expectation.
Appendix~\ref{app:fixedansatz} holds the input squeezing fixed while varying the ancilla width.

\subsection{Encoded Bell pair}
\label{sec:bell}

\begin{figure*}[t]
\centering
\includegraphics[width=\linewidth]{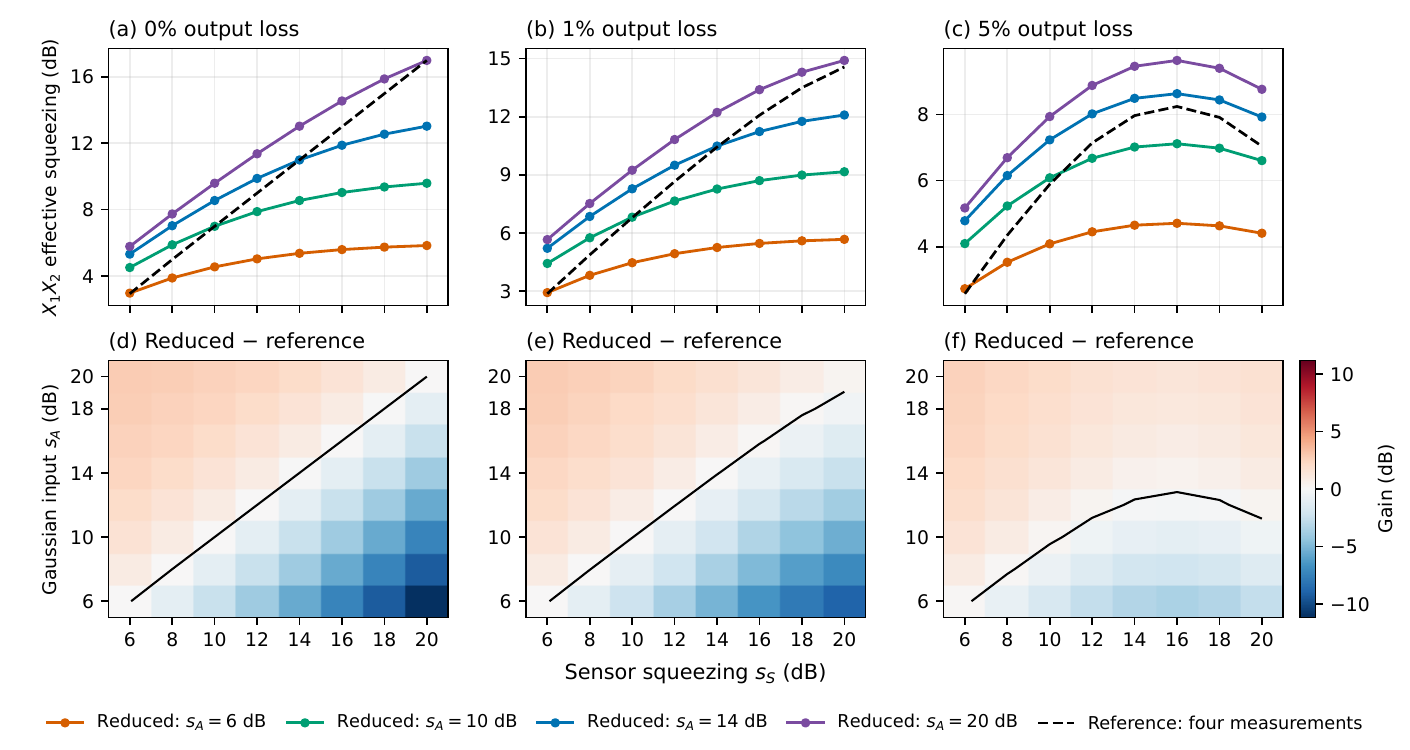}
\caption{\label{fig:bell}Bell-state output effective squeezing for $X_1X_2$,
using two ancillae in the reduced protocol and four in the reference.
Columns show $0$, $1$, and $5\%$ uniform output loss. (a)--(c) Dependence on
ancilla squeezing at the Gaussian-input squeezing values shown in the legend.
(d)--(f) Squeezing difference, reduced minus reference, over both input and ancilla widths;
black contours mark equality. Points are deterministic evaluations of the averaged
channel. The maps display the computed $8\times8$ grid without interpolation; only the
equality contours are interpolated between grid points.
At $5\%$ loss, the output squeezing peaks at finite ancilla squeezing.}
\end{figure*}

An entangled Gaussian input reduces the preparation of the Bell state $\ket{\Phi^+_L}$ to two local modular
measurements. The Gaussian input approximates the conditions $X_1X_2\ket{A^\Delta} \approx \ket{A^\Delta}$ and
$Z_1Z_2^{-1}\ket{A^\Delta} \approx \ket{A^\Delta}$; measurements of $\hat S_p^1$ and $\hat S_q^2$ supply the remaining
two generators. This is the choice encoded in the generator matrix
\begin{equation}
M_{\text{Bell}}=\frac1{\sqrt2}\begin{pmatrix}
1&1&0&0\\ 0&0&1&-1\\ \hline 0&0&2&0\\ 0&2&0&0
\end{pmatrix}.
\label{eq:Mbell}
\end{equation}
The block above the horizontal line holds the two logical generators, the block below the two single-mode stabilizers.
The complementary choice starts from a product input and measures the collective quadratures $p_1+p_2$ and $q_1-q_2$.
Here we analyze the entangled input first.

The coefficient vectors for these four generators are
\begin{align}
\bm\beta_X&=\sqrt\pi(0,0,-1,-1)^{\!\top},&
\bm\beta_Z&=\sqrt\pi(1,-1,0,0)^{\!\top},\notag\\
\bm\beta_{S_p^1}&=2\sqrt\pi(1,0,0,0)^{\!\top},&
\bm\beta_{S_q^2}&=-2\sqrt\pi(0,0,0,1)^{\!\top}.
\end{align}
The first two vectors are orthogonal and have squared norm $2\pi$.
Squeezing their normalized quadratures to variance $\Delta^2/2$ prepares the EPR
input of Eq.~\eqref{eq:passive}. It can be obtained from two equally squeezed
vacua using a local Fourier transform $F$ and a balanced beam splitter.
Each inherited expectation is then $e^{-\pi\Delta^2/2}$.

The symplectic products identify which measurement disturbs each inherited generator:
\begin{equation}
\label{eq:bellpairings}
\begin{array}{c|cc}
\ell_{S,a}&\hat S_p^1&\hat S_q^2\\\hline
X_1X_2&1&0\\
Z_1Z_2^{-1}&0&1
\end{array}.
\end{equation}
Measuring $\hat S_p^1$ multiplies the expectation of $X_1X_2$ by $B_1$, and measuring $\hat S_q^2$
multiplies that of $Z_1Z_2^{-1}$ by $B_1$. The two measured quadratures, $q_1$ and $p_2$,
commute. With the prescribed feedforward corrections, the two measurements can
be performed in either order. The reference first measures $X_1X_2$ and
$Z_1Z_2^{-1}$, then performs the same two local measurements.

By Proposition~\ref{prop:budget}, with $\nu=1$, the reduced output satisfies
\begin{align}
\label{eq:bellinh}
\overline{\langle X_1X_2\rangle}_{\rm red}
&=\overline{\langle Z_1Z_2^{-1}\rangle}_{\rm red}
=e^{-\pi\Delta^2/2}B_1,\\
\label{eq:bellmeas}
\overline{\langle\hat S_p^1\rangle}
&=\overline{\langle\hat S_q^2\rangle}=\mathsf{M}_1,
\end{align}
where Eq.~\eqref{eq:bellmeas} holds for both protocols. In the reference,
\begin{equation}
\label{eq:bellref}
\overline{\langle X_1X_2\rangle}_{\rm ref}
=\overline{\langle Z_1Z_2^{-1}\rangle}_{\rm ref}=\mathsf{M}_1B_1.
\end{equation}
For either inherited generator, the leading effective variances are
\begin{equation}
\Deff^2{}_{\rm red}=\frac{\Delta^2+\Delta_S^2}{2},
\qquad \Deff^2{}_{\rm ref}=\Delta_S^2.
\end{equation}
The reduced protocol therefore gives larger inherited expectations when
$\Delta^2<\Delta_S^2$ to leading order, while using two ancillae instead of four.
At equal widths the leading output squeezing agrees; the exact values differ
by exponentially small corrections because the exact crossover is
$e^{-\pi\Delta^2/2}>\mathsf{M}_1$.

\paragraph*{Same Bell state, same output target.}
Suppose both GKP ancillae have $12$~dB of squeezing and we require
at least $10$~dB of effective squeezing on each of the four
generators in Eq.~\eqref{eq:Mbell}, before loss. The two measured
generators reach $12$~dB for the product input and $15.01$~dB
for the entangled input. For the inherited pair,
$\Pi_S=B_1$ and $2V_\star=0.1$, so the largest allowed input
width satisfies
\[
\Delta^2=0.1+\frac{4\ln B_1}{\lVert\bm\beta_S\rVert^2}.
\]
A product input inherits the two local generators of squared
length $4\pi$ and requires $11.65$~dB per mode. Each ancilla
must couple to both modes. An entangled input inherits the two
collective generators of squared length $2\pi$ and requires
$14.33$~dB per mode, but each ancilla couples to a single mode. The same back-action factor adds a larger effective variance for the
shorter displacement. Both circuits consume two GKP ancillae.
Appendix~\ref{app:standard} compares a further option using two
qunaughts and a beam splitter.

\paragraph*{Output loss.}
At fixed Gaussian-input squeezing, the output squeezing saturates as the ancilla improves: the lossless reduced curves approach the input squeezing
[Fig.~\ref{fig:bell}(a)]. Output loss lowers the attainable squeezing and, at
$5\%$, produces a maximum at finite ancilla squeezing [Fig.~\ref{fig:bell}(c)]. The fact that more ancilla squeezing can decrease the output quality might appear surprising. It follows from an effect of loss discussed in Sec.~\ref{sec:loss}: loss effectively shifts lattice peaks toward the origin of phase space in proportion to their distance from the origin. More highly squeezed states have more peaks far from the origin and hence suffer more from this effect. In principle this effect can be compensated with phase-insensitive amplification, or even post-processing in some cases. For the sake of simplicity, and to keep the analysis independent of the application, we do not detail such approaches here.
The squeezing-difference maps of Fig.~\ref{fig:bell}(d)--(f) show where the reduced protocol has the larger $X_1X_2$ expectation
for each loss rate.

\subsection{Encoded GHZ state: product and entangled Gaussian inputs}
\label{sec:ghz}

The three-mode state $(\ket{000}_L+\ket{111}_L)/\sqrt2$ can be prepared either
from a product Gaussian input using collective modular measurements
or from an entangled Gaussian input using local modular measurements.
We refer to the two reduced protocols by their inputs, the product input and the entangled input.
Both reduced protocols use three GKP ancillae; each corresponding reference uses six
[Fig.~\ref{fig:ghzcircuits} in Appendix~\ref{app:ghzcircuits}].

\begin{figure*}[t]
\centering
\includegraphics[width=0.95\linewidth]{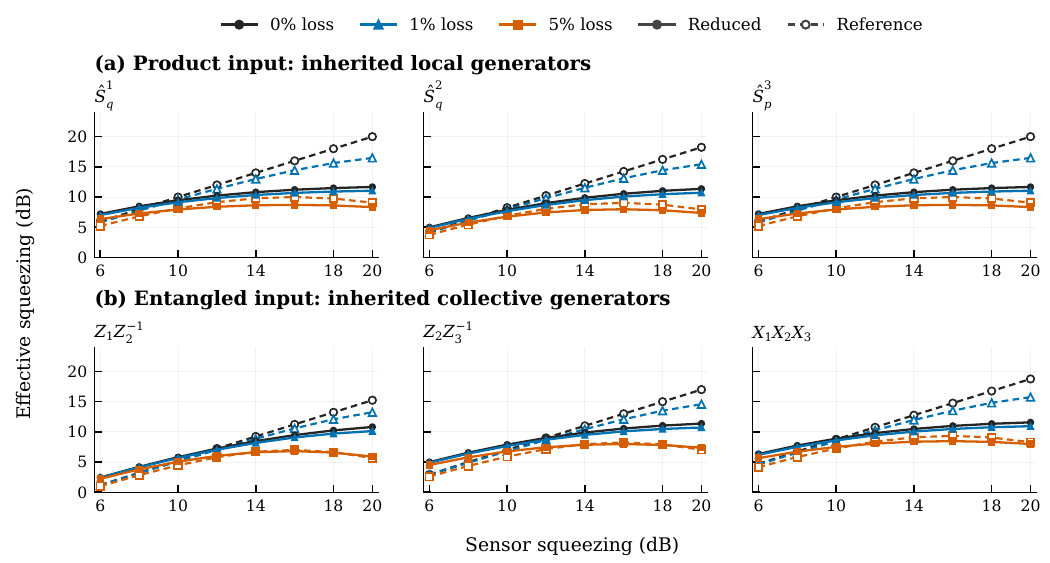}
\caption{\label{fig:ghz}GHZ effective squeezing of the inherited generators of the two protocols,
three in each, at $12$~dB Gaussian-input squeezing ($\Delta=0.2512$). (a) Local generators, inherited by the product input, with its reference. (b) Collective
generators, inherited by the entangled input, with its reference. Uniform loss follows preparation. Without loss, directly measured
expectations agree exactly with their corresponding reference values, so they are not shown; inherited
expectations follow Eq.~\eqref{eq:ghzAinh}.
Points evaluate the averaged channel deterministically; connecting lines guide the eye.}
\end{figure*}

The target state has three local generators,
\begin{equation}
\hat S_q^1,\qquad\hat S_q^2,\qquad\hat S_p^3,
\end{equation}
and three collective generators,
\begin{equation}
Z_1Z_2^{-1},\qquad Z_2Z_3^{-1},\qquad X_1X_2X_3.
\end{equation}
The local generators depend on the commuting quadratures $p_1,p_2,q_3$;
the collective generators depend on $q_1-q_2,q_2-q_3,p_1+p_2+p_3$, which also commute.
Thus measurements within either group do not disturb one another's stabilizer
expectations. With the specified feedforward corrections, their order within the
group does not change the output. Measurements from different groups can cause
back-action, as shown by the nonzero symplectic products:
\begin{equation}
\label{eq:ghzpairings}
\begin{array}{c|rrr}
\ell_{S,a}&Z_1Z_2^{-1}&Z_2Z_3^{-1}&X_1X_2X_3\\\hline
\hat S_q^1&1&0&0\\
\hat S_q^2&-1&1&0\\
\hat S_p^3&0&0&-1
\end{array}.
\end{equation}
Each nonzero entry contributes one factor $B_1$ to the generator disturbed by
that measurement. The local stabilizers have squared displacement length $4\pi$;
the collective vectors have squared norms $2\pi,2\pi,3\pi$, respectively.
These lengths determine the expectations supplied by the Gaussian input.
The inherited ($\boldsymbol\xi$) and measured ($\boldsymbol\eta$) roles of the
local and collective generators are reversed between the two inputs.

\paragraph*{Product input and collective measurements.}
The Gaussian input is
\begin{equation}\begin{aligned}
\ket{A^\Delta}&= S(-r_\Delta)\otimes S(-r_\Delta)\otimes S(r_\Delta)\ket{\mathrm{vac}}\\&\xrightarrow{r_\Delta\to\infty}\ket{0}_p\ket{0}_p\ket{0}_q,
\end{aligned}\end{equation}
with variance $\Delta^2/2$ in $p_1,p_2,q_3$.
It supplies $e^{-\pi\Delta^2}$ for each local stabilizer expectation.
The three collective measurements set each collective expectation to $\mathsf{M}_1$, and their
back-action reduces the inherited expectations.
The middle mode receives two factors because $p_2$ fails to commute with both
$q_1-q_2$ and $q_2-q_3$. Each other inherited quadrature is disturbed by only one
collective measurement.
The reference for the product input measures the local generators first. Each of their expectations is
initially set to $\mathsf{M}_1$ and then receives the same back-action as in the reduced protocol.

\paragraph*{Entangled input and local measurements.}
A continuous-variable GHZ input squeezes the subspace spanned by
$q_1-q_2,q_2-q_3,p_1+p_2+p_3$.
It is prepared by passively mixing three equally squeezed vacua, with covariance
given by Eq.~\eqref{eq:SigmaA} for the projector onto this subspace.
Its collective stabilizer expectations are $e^{-\pi\Delta^2/2}$ for each
$Z$ pair and $e^{-3\pi\Delta^2/4}$ for $X_1X_2X_3$.
The remaining measurements couple an ancilla to one data mode at a time and set each local
expectation to $\mathsf{M}_1$.
Here $Z_1Z_2^{-1}$ is disturbed by both momentum measurements, whereas each
other collective generator is disturbed by only one local measurement.
The reference for the entangled input measures the collective generators first and the local generators last.

Proposition~\ref{prop:budget} with the products of
Eq.~\eqref{eq:ghzpairings} gives the outcome-averaged expectations
\begin{equation}
\label{eq:ghzAinh}\alsolabel{eq:ghzAmeas}\alsolabel{eq:ghzAref}%
\alsolabel{eq:ghzBmeas}\alsolabel{eq:ghzBinh}\alsolabel{eq:ghzBref}%
\setlength{\arraycolsep}{3.5pt}
\begin{array}{l|cc|cc}
&\multicolumn{2}{c|}{\text{product input}}&\multicolumn{2}{c}{\text{entangled input}}\\
&\text{reduced}&\text{reference}&\text{reduced}&\text{reference}\\\hline
Z_1Z_2^{-1}&\mathsf{M}_1&\mathsf{M}_1&e^{-\pi\Delta^2/2}B_1^2&\mathsf{M}_1B_1^2\\
Z_2Z_3^{-1}&\mathsf{M}_1&\mathsf{M}_1&e^{-\pi\Delta^2/2}B_1&\mathsf{M}_1B_1\\
X_1X_2X_3&\mathsf{M}_1&\mathsf{M}_1&e^{-3\pi\Delta^2/4}B_1&\mathsf{M}_1B_1\\\hline
\hat S_q^1&e^{-\pi\Delta^2}B_1&\mathsf{M}_1B_1&\mathsf{M}_1&\mathsf{M}_1\\
\hat S_q^2&e^{-\pi\Delta^2}B_1^2&\mathsf{M}_1B_1^2&\mathsf{M}_1&\mathsf{M}_1\\
\hat S_p^3&e^{-\pi\Delta^2}B_1&\mathsf{M}_1B_1&\mathsf{M}_1&\mathsf{M}_1
\end{array}
\end{equation}

The two reference orders produce different finite-energy outputs.
In each case, the three generators measured first accumulate four back-action
factors in total, while those measured last retain expectation $\mathsf{M}_1$.
Reversing the groups changes which generators receive those factors; it cannot
give all six generators the undisturbed value $\mathsf{M}_1$.

For the product input, all three inherited expectations exceed their reference values
when $\Delta^2<\Delta_S^2/2$ to leading order. For the entangled input, the corresponding
conditions are $\Delta^2<\Delta_S^2$ for the two $Z$ pairs and
$\Delta^2<2\Delta_S^2/3$ for $X_1X_2X_3$.
The common factors $B_1$ cancel in each comparison, so the different thresholds arise from the inherited displacement lengths.
To leading order, matching all inherited generators thus requires
$3.01$~dB more input than ancilla squeezing with the product input and $1.76$~dB
more with the entangled input. These thresholds are relative to two different references, whereas the two Bell inputs were compared at
a common output target (Sec.~\ref{sec:bell}).
The entangled input replaces collective modular measurements with Gaussian entanglement
and local ancilla couplings. It also changes which output stabilizers are limited
by the finite squeezing of the Gaussian input.

In Fig.~\ref{fig:ghz}, the lossless inherited curves approach the fixed input squeezing
of $12$~dB as the ancilla squeezing increases. Directly measured generators continue
to improve. With $5\%$ output loss, several curves instead peak at finite ancilla squeezing.

\endgroup

\begingroup
\section{Measurement-free preparation with qubit--oscillator interactions}
\label{sec:qubit}
The previous sections focused on idealized modular measurements with GKP ancillae, to highlight the advantages and
trade-offs of the reduced protocol in a theoretically simple setting. We now show that our main results remain useful
in a setup close to experiments recently performed in trapped-ion systems.
The grid structure associated with the stabilizer conditions not supplied by the Gaussian input can then be built by
qubit--oscillator interactions instead of modular measurements~\cite{hastrup_measurement-free_2021}. For the ideal
pulse sequences considered here, the magnitudes $|\langle\hat S\rangle|$ of the inherited stabilizer expectations are
preserved under the conditions of Proposition~\ref{prop:nobackaction}. The complementary stabilizer expectations
depend on the input state and the pulse parameters. Each modular measurement is thus replaced by a pulse sequence.
The Gaussian-input construction uses one pulse sequence per canonical pair, and the vacuum reference of
Sec.~\ref{sec:qubitrules} uses two. We stress that this comparison concerns these two circuits and does not give a
lower bound for preparation from vacuum.

For an encoded Bell pair (Sec.~\ref{sec:ion}), both circuits use two squeezed inputs and two pulse
sequences. They differ in whether the beam splitter acts before or after the grids form, and in which quadratures the
qubit couples to. In the trapped-ion experiment of Ref.~\cite{fontbote-schmidt_error_2026}, the beam splitter acts on the prepared grids.

\subsection{Single-mode preparation from a squeezed input}
\label{sec:hastrup}

We begin with a single mode, where the protocol of Hastrup
\emph{et al.}~\cite{hastrup_measurement-free_2021} is a measurement-free
analogue of Sec.~\ref{sec:square-warmup}. It turns a momentum-squeezed
vacuum into a square grid state using one qubit. Both square
code stabilizers are targeted here. The logical state depends on a
final displacement, as explained below. The input approximately satisfies the condition set by
$\hat S_q=e^{-2i\sqrt\pi\phat}$, so $\hat S_q$ is inherited from the Gaussian
input. The qubit imposes the condition of the complementary
stabilizer $\hat S_p=e^{2i\sqrt\pi\qhat}$, and leaves $\langle\hat S_q\rangle$
unchanged.

For a canonical pair $(\hat Q,\hat P)$ with $[\hat Q,\hat P]=i$, round $k$
applies three qubit--oscillator gates (pulses): a qubit rotation $\hat U_k$,
then the displacement gate $\hat V_k$ and the disentangling gate $\hat W_k$ of
Ref.~\cite{hastrup_measurement-free_2021},
\begin{equation}
\begin{aligned}
\hat U_k&=e^{iu_k\hat Q\hat\sigma_y},&
\hat V_k&=e^{iv_k\hat P\hat\sigma_x},&
\hat W_k&=e^{iw_k\hat Q\hat\sigma_y}.
\end{aligned}
\label{eq:qubit-round}
\end{equation}
The displacement gate is a conditional displacement: it shifts $\hat Q$ by
$-v_k$ on the $\hat\sigma_x=+1$ branch of the qubit and by $+v_k$ on the
$\hat\sigma_x=-1$ branch; $\hat U_k$ and $\hat W_k$ rotate the qubit by an
angle proportional to $\hat Q$.

Consider one round acting on the ideal input $\ket{Q=0}$, with the qubit in
$\hat\sigma_z\ket{0}_a=\ket{0}_a$. The displacement gate splits the wave
packet into two copies correlated with the two eigenstates of $\hat\sigma_x$,
which entangles the oscillator with the qubit. The disentangling gate then
rotates the qubit by an angle proportional to each copy's value of $\hat Q$,
which brings both copies to a common qubit state and removes the entanglement.
Each later round splits every peak again, with $\hat U_k$ setting the weights
of the two new peaks, so $N$ rounds produce $2^N$ peaks spaced by $2\sqrt\pi$
under an envelope set by the $u_k$. The pulse sequence is
\begin{equation}
\hat{\mathcal U}_N(\hat Q,\hat P)
=(\hat W_N\hat V_N\hat U_N)\cdots(\hat W_1\hat V_1\hat U_1),
\label{eq:qubit-ladder}
\end{equation}
with $u_1=0$ and the strengths $v_k,w_k$ of
Ref.~\cite{hastrup_measurement-free_2021}, listed with the $u_k$ of our
figures in Appendix~\ref{app:qubitchecks}; each $v_k$ is an integer multiple
of $\sqrt\pi$. The qubit is traced out only after all $N$ rounds; any
qubit--oscillator entanglement remaining at finite squeezing then leaves the
oscillator mixed.

For the momentum-squeezed input $S(-r)\ket{\mathrm{vac}}$, of width
$\Delta=e^{-r}$, the sequence acts on $(\hat Q,\hat P)=(-\phat,\qhat)$, and
every gate then commutes with $\hat S_q$: $\hat U_k$ and $\hat W_k$ are
functions of $\phat$, and each displacement gate shifts $\phat$ by an integer
multiple of $\sqrt\pi$. Hence $\langle\hat S_q\rangle$ and its effective
squeezing keep their input values for any $N$:
\begin{equation}
|\langle\hat S_q\rangle|=e^{-\pi\Delta^2},\qquad
\Deff^2[\hat S_q]=\tfrac12\Delta^2.
\label{eq:qubit-single-inherited}
\end{equation}
The complementary expectation depends on the coherence between
peaks separated by a grid period. It therefore depends on the
input width and the pulses. For comparison, a modular measurement
sets its own averaged expectation through the ancilla alone
[Eq.~\eqref{eq:same}] and reduces an inherited expectation by the
factor $B_\ell$ when $\ell\ne0$ [Eq.~\eqref{eq:Gfactor}].

\subsection{Multimode preparation and comparison with a vacuum input}
\label{sec:qubitrules}

For $n$ modes, the Gaussian input of Theorem~\ref{thm:main} supplies the $n$
inherited conditions, and one pulse sequence per canonical pair imposes the
$n$ complementary ones, half as many as the vacuum reference.

Adding a complete set of commuting logical generators to the code stabilizers
fixes the target state. The resulting lattice defines a one-dimensional code
space, so every $d_j$ in its canonical form~\eqref{eq:canonical} equals one;
in suitable canonical pairs $(\hat Q_j,\hat P_j)$, with signs chosen so that
the target has eigenvalue $+1$, its position-type and momentum-type generators read
\begin{equation}
\hat S^{\xi}_j=e^{i\sqrt\pi\hat Q_j},\qquad
\hat S^{\eta}_j=e^{i2\sqrt\pi\hat P_j},\qquad
[\hat Q_j,\hat P_k]=i\delta_{jk},
\label{eq:qubit-target-cells}
\end{equation}
with $[\hat Q_j,\hat Q_k]=[\hat P_j,\hat P_k]=0$.
In terms of the measured quadrature $\hat Q_j^{\rm meas}$ and its conjugate $\hat P_j^{\rm meas}$
of Eq.~\eqref{eq:canonicalduals}, with $d_j=1$, these pairs are
$(\hat Q_j,\hat P_j)=(-\sqrt2\,\hat P_j^{\rm meas},\hat Q_j^{\rm meas}/\sqrt2)$. For one mode with
$(\hat Q,\hat P)=(-\phat,\qhat)$, $\hat S^{\xi}=X_L$ and $(\hat S^{\xi})^2=\hat S_q$.
After the sign correction the target is $\ket{+_L}$, whereas
Sec.~\ref{sec:square-warmup} measures $Z_L$ to select $\ket{0_L}$. The
Gaussian input squeezes the commuting quadratures $\hat Q_j$ and so supplies
the conditions set by the $\hat S^{\xi}_j$. Each sequence
$\hat{\mathcal U}_N(\hat Q_j,\hat P_j)$, with a reset qubit, turns the
squeezed peak into a comb of period $2\sqrt\pi$, as $\hat S^{\eta}_j=1$ requires.

When a sequence couples the qubit to a collective quadrature of
several modes, the inherited magnitudes are preserved if the qubit rotations commute with the
inherited generators and the conditional displacements change their phases
only by known signs.
\begin{proposition}[Inherited effective squeezing]
\label{prop:nobackaction}
Let the inherited generators
$\hat S_i^{\mathrm{inh}}=e^{i\bm\beta_i^{\!\top}\vx}$ have coefficient vectors
$\bm\beta_i$ spanning the subspace $\mathcal V$ of Theorem~\ref{thm:main}.
Suppose each pulse sequence uses a canonical pair $(\hat Q_j,\hat P_j)$ with
$\hat Q_j=\bm a_j^{\!\top}\vx$, $\bm a_j\in\mathcal V$, and its conditional
displacement $\hat V_k$ shifts phase space by $\bm t_k$ on the
$\hat\sigma_x=+1$ branch, with
\begin{equation}
\bm\beta_i^{\!\top}\bm t_k\in\pi\Zbb
\label{eq:qubit-integrality}
\end{equation}
for every inherited generator. Then every gate preserves each inherited
generator up to a scalar sign. For the Gaussian input of
Theorem~\ref{thm:main},
\begin{equation}
\big|\langle\hat S_i^{\mathrm{inh}}\rangle\big|
=e^{-\lVert\bm\beta_i\rVert^2\Delta^2/4},\qquad
\Deff^2[\hat S_i^{\mathrm{inh}}]=\tfrac12\Delta^2
\label{eq:qubit-nobackaction}
\end{equation}
for any number of rounds and any input squeezing.
\end{proposition}
\begin{proof}
Since $\mathcal V$ is Lagrangian, $\bm\beta_i^{\!\top}J\bm a_j=0$, so
$\hat U_k$ and $\hat W_k$ commute with $\hat S_i^{\mathrm{inh}}$. For the
remaining gate,
\begin{equation}
\hat V_k^\dagger\hat S_i^{\mathrm{inh}}\hat V_k
=\hat S_i^{\mathrm{inh}}\,
 e^{i\bm\beta_i^{\!\top}\bm t_k\hat\sigma_x}.
\label{eq:qubit-backactionHeis}
\end{equation}
Equation~\eqref{eq:qubit-integrality} makes the last factor $\pm I$. Tracing
out or resetting the qubit therefore preserves the modulus.
Equation~\eqref{eq:qubit-nobackaction} follows from
Eq.~\eqref{eq:ansatzvalue}.
\end{proof}
The same holds for every integer power of an inherited generator, so the
corresponding modular-quadrature distribution only shifts by a known amount;
residual qubit--oscillator entanglement does not alter this.
A trace-preserving channel acting only on the qubit between ideal gates leaves each oscillator
expectation unchanged at that step. The sign relation above then preserves the inherited magnitudes
through the remaining gates, even if the qubit reset is imperfect. An error during $\hat V_k$ can change them, because the
oscillator is then translated by only part of $\bm t_k$.

Each displacement gate shifts $\hat Q_j$ by $-v_k\hat\sigma_x$, which
preserves $|\langle\hat S^{\xi}_j\rangle|$ because $\sqrt\pi v_k\in\pi\Zbb$. Their
total, $\sum_kv_k=-\sqrt\pi$, flips the sign of every odd power of $\hat S^{\xi}_j$,
\begin{equation}
\langle(\hat S^{\xi}_j)^m\rangle_{\mathrm{out}}
=(-1)^m\langle(\hat S^{\xi}_j)^m\rangle_{\mathrm{in}},
\qquad m\in\Zbb ,
\label{eq:qubit-harmonics}
\end{equation}
which a fixed displacement of $\hat Q_j$ by $\sqrt\pi$ removes; with $m=2$,
Eq.~\eqref{eq:qubit-harmonics} recovers the single-mode result that the pulses preserve $\hat S_q=(\hat S^{\xi})^2$ exactly
(Sec.~\ref{sec:hastrup}). After the qubit is traced
out, sequences on different pairs give commuting oscillator channels, and
each leaves the inherited and imposed generators of the other
pairs unchanged, since their quadratures commute; hence all $n$ inherited
magnitudes are preserved. This
concerns the gates alone, so it also holds when the Gaussian input correlates
the canonical pairs at finite squeezing.

For a vacuum input we target both sets of conditions~\eqref{eq:qubit-target-cells},
using two sequences per pair. The first acts on the
complementary pair
\begin{equation}
(\hat Q_j^{\mathrm c},\hat P_j^{\mathrm c})
=(-2\hat P_j,\hat Q_j/2).
\label{eq:qubit-complementary-cell}
\end{equation}
It imposes the condition of $\hat S^{\xi}_j=e^{i2\sqrt\pi\hat P_j^{\mathrm c}}$ and
preserves $(\hat S^{\eta}_j)^{-1}=e^{i\sqrt\pi\hat Q_j^{\mathrm c}}$ up to a sign,
because its gates are functions of $\hat Q_j^{\mathrm c}$ or shift it by
integer multiples of $\sqrt\pi$. The second, on $(\hat Q_j,\hat P_j)$, imposes
that of $\hat S^{\eta}_j$ and for the same reason preserves
$|\langle\hat S^{\xi}_j\rangle|$. With qubit resets and sign-correcting
displacements, the vacuum reference targets the same encoded stabilizer state
as the Gaussian-input construction, logical generators included; preparing
only the code stabilizers can leave the logical state unspecified, as in the
vacuum construction of Ref.~\cite{hastrup_measurement-free_2021}.

Unlike the inherited expectations, those that a sequence imposes depend on the
state entering it. For the ideal input $\ket{Q_j=0}$ and $u_k=0$, the $2^N$
peaks sit at $Q_j=(2m-2^N-1)\sqrt\pi$, $m=1,\ldots,2^N$, with equal weights,
and the qubit is disentangled. With the rotations of
Appendix~\ref{app:qubitchecks} the amplitudes have a common phase,
so adjacent peaks contribute coherently. After the sign correction,
\begin{equation}
\langle\hat S^{\xi}_j\rangle=1,\qquad
\langle\hat S^{\eta}_j\rangle=1-2^{-N},
\label{eq:qubit-uniform-comb}
\end{equation}
since a translation by $2\sqrt\pi$ maps $2^N-1$ of the $2^N$ peaks onto peaks.
These expectations approach unity when we take the infinite
squeezing limit first and then increase $N$. At finite squeezing,
equal round counts do not guarantee equal output quality.

\begin{figure*}[t]
\centering
\includegraphics[width=\textwidth]{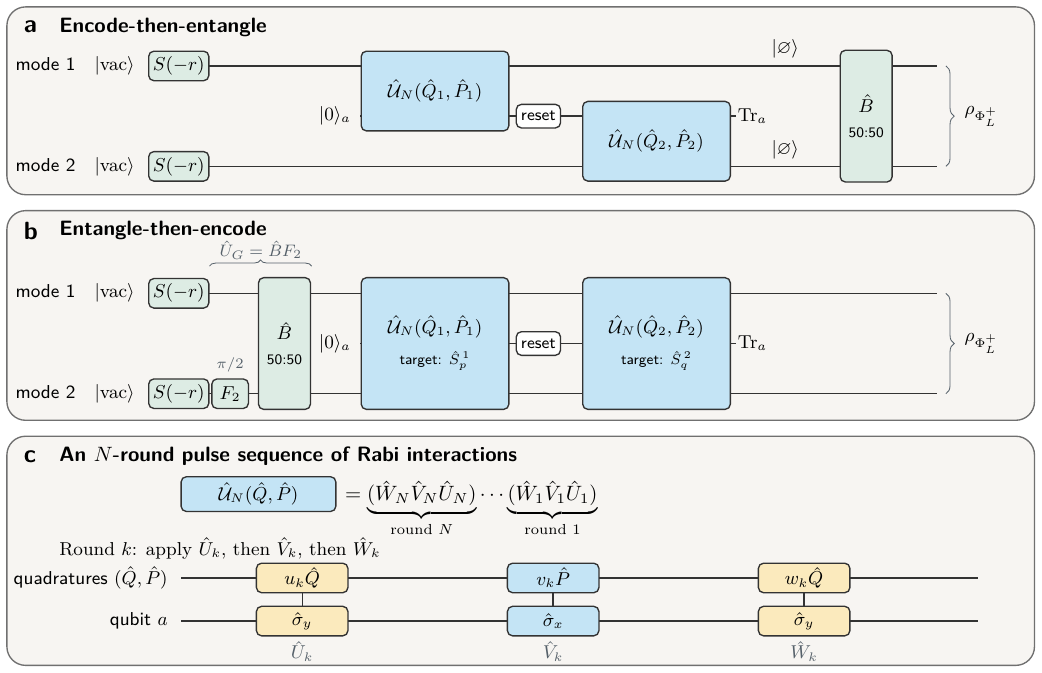}
\caption{\label{fig:bell-qubit-circuits}Measurement-free Bell-state preparation.
(a) Encode-then-entangle: beam splitter on the qunaughts. (b)
Entangle-then-encode: beam splitter on the squeezed inputs. Each circuit has its own canonical pairs $(\hat Q_j,\hat P_j)$
[Eqs.~\eqref{eq:qubit-reference-cells} and~\eqref{eq:qubit-half-cells}].
(c) The $N$-round pulse sequence of Eq.~\eqref{eq:qubit-ladder} and one of its
rounds; linked boxes $A$ and $\hat\sigma_\nu$ denote $e^{iA\hat\sigma_\nu}$.
The qubit is kept through all $N$ rounds and reset between sequences; fixed
displacements are omitted.}
\end{figure*}

\paragraph*{Matching two expectations in one round.}
We now ask whether squeezing can replace a sequence at fixed output quality.
The qunaught stabilizers
$\hat S^{\xi}=e^{i\sqrt{2\pi}\qhat}$ and $\hat S^{\eta}=e^{i\sqrt{2\pi}\phat}$ are the
generators~\eqref{eq:qubit-target-cells} of the pair
$(\hat Q,\hat P)=(\sqrt2\qhat,\phat/\sqrt2)$, whose complementary pair is
$(-\sqrt2\phat,\qhat/\sqrt2)$. With the qubit initialized in $\ket{0}_a$ and
traced out after the sequence, the $N=1$ oscillator channel $\Lambda_1$
satisfies, in the Heisenberg picture,
\begin{equation}
\Lambda_1^\dagger(\hat T)=\tfrac12(I-\hat T^2),
\qquad \hat T=e^{i2\sqrt\pi\hat P},
\label{eq:qubit-one-round-channel}
\end{equation}
for the stabilizer $\hat T$ whose condition the sequence imposes. This follows
from conjugating $\hat T$ through $\hat W_1\hat V_1$ and taking the qubit
expectation. From vacuum, where
$\langle(\hat S^{\xi})^2\rangle=\langle(\hat S^{\eta})^2\rangle=e^{-2\pi}$, the two $N=1$
sequences give
\begin{equation}
|\langle\hat S^{\xi}\rangle|=|\langle\hat S^{\eta}\rangle|
=C_{\mathrm{vac}},\qquad C_{\mathrm{vac}}=\frac{1-e^{-2\pi}}{2},
\label{eq:qubit-vacuum-one-round}
\end{equation}
whereas a position-squeezed Gaussian of width $\Delta$ followed by the single
sequence in $(\sqrt2\qhat,\phat/\sqrt2)$ gives
\begin{equation}
|\langle\hat S^{\xi}\rangle|=e^{-\pi\Delta^2/2},\qquad
|\langle\hat S^{\eta}\rangle|=\frac{1-e^{-2\pi/\Delta^2}}{2}.
\label{eq:qubit-squeezed-one-round}
\end{equation}
Choosing $\Delta^2=-2\ln C_{\mathrm{vac}}/\pi\approx0.44<1$ (about $3.5$~dB) matches
$|\langle\hat S^{\xi}\rangle|$, while $|\langle\hat S^{\eta}\rangle|$ rises only by $9\times10^{-4}$, from
$C_{\mathrm{vac}}\approx0.49907$ to $0.4999997$, just below its ideal one-round value $1/2$ [Eq.~\eqref{eq:qubit-uniform-comb}]. Squeezing thus replaces one pulse sequence
without reducing either magnitude. This comparison concerns two observables,
not the full output states.

At equal $N$, the Gaussian-input construction uses half as many
qubit--oscillator pulses as the vacuum reference, $2nN$ against $4nN$. The
first pulse of a sequence is absent because $u_1=0$, and for each $k<N$ the
adjacent pulses $\hat W_k$ and $\hat U_{k+1}$ have the same generator and
combine into one, so each sequence contains $N$ pulses generated by
$\hat Q\hat\sigma_y$ and $N$ generated by $\hat P\hat\sigma_x$.
This count assumes nonzero merged strengths. If the
hardware couples the qubit to one mode at a time, a pulse on a collective
quadrature requires a separate operation on each mode it addresses. With
$\mathrm{wt}(Q_j)$ and $\mathrm{wt}(P_j)$ the numbers of modes in $\hat Q_j$ and $\hat P_j$, the
individual-mode pulse counts are
\begin{equation}
N\sum_{j=1}^n\bigl[\mathrm{wt}(Q_j)+\mathrm{wt}(P_j)\bigr]
\enspace\hbox{and}\enspace
2N\sum_{j=1}^n\bigl[\mathrm{wt}(Q_j)+\mathrm{wt}(P_j)\bigr],
\label{eq:qubit-pulse-count}
\end{equation}
and for the complementary pair the two mode counts swap. These totals exclude Gaussian preparation, fixed displacements
and resets. With one reset per sequence, the reduced circuit also halves
the reset count. Pulse strengths affect gate durations, so halving the
pulse count need not halve the preparation time.

\subsection{Bell preparation with the beam splitter before or after grid formation}
\label{sec:ion}

Both circuits in Fig.~\ref{fig:bell-qubit-circuits} target the Bell state
$\ket{\Phi^+_L}$ using two momentum-squeezed vacua $S(-r)\ket{\mathrm{vac}}$, two pulse sequences and a balanced beam splitter.
Applying the beam splitter first preserves the input squeezing on both two-mode correlations but requires more single-mode pulses.

The encode-then-entangle circuit mixes two qunaughts on a balanced beam splitter
\cite{walshe_continuous-variable_2020}. We use the pulse family
of Eq.~\eqref{eq:qubit-ladder} for each qunaught. The experiment of
Ref.~\cite{fontbote-schmidt_error_2026} used different pulse parameters.

The sequences act on the local canonical pairs
\begin{equation}
(\hat Q_j,\hat P_j)
=(-\sqrt2\,\phat_j,\qhat_j/\sqrt2),\qquad j=1,2.
\label{eq:qubit-reference-cells}
\end{equation}
The input supplies $\hat S^{\xi}_j=e^{-i\sqrt{2\pi}\phat_j}$, and sequence $j$
imposes $\hat S^{\eta}_j=e^{i\sqrt{2\pi}\qhat_j}$. The qubit is reset between
the sequences, so the two modes remain in a product state.

In the entangle-then-encode circuit, the Gaussian network $\hat U_G=\hat BF_2$
acts on the squeezed inputs first, with
\begin{equation}
F_2=e^{-i\pi\hat n_2/2},\qquad
\hat B=e^{-i\pi(\qhat_1\phat_2-\phat_1\qhat_2)/4}.
\label{eq:qubit-passive-network}
\end{equation}
The phase rotation $F_2$ converts the momentum squeezing of mode 2 into position squeezing,
and $\hat B$ then produces the two-mode squeezed input of Sec.~\ref{sec:bell},
squeezed in $\phat_1+\phat_2$ and $\qhat_1-\qhat_2$. The sequences act on the
canonical pairs
\begin{align}
(\hat Q_1,\hat P_1)
&= (-(\phat_1+\phat_2),\qhat_1),\nonumber\\
(\hat Q_2,\hat P_2)
&= (\qhat_1-\qhat_2,-\phat_2).
\label{eq:qubit-half-cells}
\end{align}
The input supplies $\hat S^{\xi}_1=X_1X_2$ and $\hat S^{\xi}_2=Z_1Z_2^{-1}$,
and the sequences impose $\hat S^{\eta}_1=\hat S_p^1$ and
$\hat S^{\eta}_2=\hat S_q^2$.

Proposition~\ref{prop:nobackaction} requires each $\hat Q_j$ to lie in
$\mathcal V$, that is, to be squeezed by the input, so in this circuit $\hat U_k$ and $\hat W_k$ couple the qubit to
$\phat_1+\phat_2$ or $\qhat_1-\qhat_2$, and the displacement gates $\hat V_k$
to one mode. Each collective pulse factorizes exactly into single-mode
pulses, for example
\begin{equation}
e^{-iu_k(\phat_1+\phat_2)\hat\sigma_y}
=e^{-iu_k\phat_1\hat\sigma_y}e^{-iu_k\phat_2\hat\sigma_y},
\label{eq:qubit-local-factors}
\end{equation}
so no beam splitter is needed to reach the collective quadrature. After
adjacent pulses are combined, each sequence contains $2N$ single-mode pulses
for its collective quadrature and $N$ for $\hat P_j$: $6N$ in total, against
$4N$ with the beam splitter on the grid states
[Eq.~\eqref{eq:qubit-pulse-count}].

With
\begin{equation}
P_\pm=e^{-i\sqrt\pi(\phat_1\pm\phat_2)},\qquad
Q_\pm=e^{i\sqrt\pi(\qhat_1\pm\qhat_2)},
\label{eq:qubit-bell-generators}
\end{equation}
the beam splitter on the grid states turns the qunaught stabilizers
$\hat S^{\xi}_1,\hat S^{\xi}_2$ of Eq.~\eqref{eq:qubit-reference-cells} into
$P_+,(P_-)^{-1}$ and $\hat S^{\eta}_1,\hat S^{\eta}_2$ into $Q_+,(Q_-)^{-1}$.
In Eq.~\eqref{eq:Mbell}, $X_1X_2=P_+$, $Z_1Z_2^{-1}=Q_-$,
$\hat S_p^1=Q_+Q_-$ and $\hat S_q^2=P_+(P_-)^{-1}$. This
unimodular change preserves the target lattice. Appendix~\ref{app:qubitchecks}
gives the displacements correcting the signs.

Figure~\ref{fig:bell-qubit-squeezing} shows the output effective squeezing for
$N=2$ and $3$, with $(u_1,\ldots,u_N)=(0,0.045)$ and $(0,0.053,0.033)$ from
Ref.~\cite{hastrup_measurement-free_2021} and $v_k,w_k$ from
Eq.~\eqref{eq:qubit-vw}. The inherited generators keep the input effective
squeezing (Proposition~\ref{prop:nobackaction}). The magnitude of
$\langle\hat S^{\eta}_j\rangle$ just after sequence $j$ is
nearly the same in both circuits. On the plotted grid the difference is at most $1.4\times10^{-3}$ (largest at vacuum input). The entangled input adds
$\Delta^2/4$ to the variance of $\hat P_j$. For $N=1$ the
sensitivity to this change is exponentially small
[Eq.~\eqref{eq:qubit-one-round-channel}]. Appendix~\ref{app:qubitchecks}
describes the calculation for the plotted rounds.

\begin{figure}[t]
\centering
\includegraphics[width=\columnwidth]{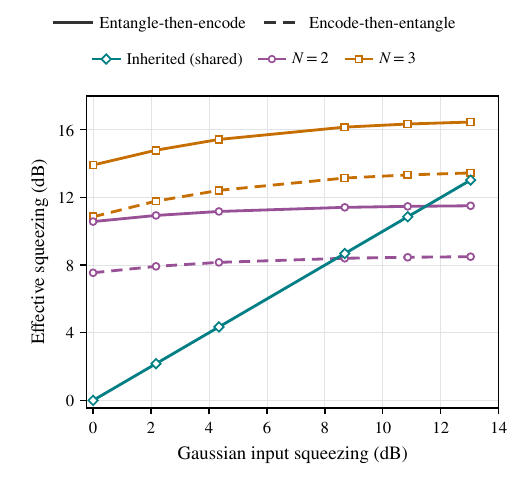}
\caption{\label{fig:bell-qubit-squeezing}Noiseless output effective squeezing
for $N=2,3$ rounds per sequence, against the input squeezing
$s_{\mathrm{in}}=20r/\ln 10$. The inherited curve shows $(P_+,P_-)$ for
encode-then-entangle and $(P_+,Q_-)$ for entangle-then-encode, the
complementary curves $(Q_+,Q_-)$ (dashed) and $(\hat S_p^1,\hat S_q^2)$ (solid).
For encode-then-entangle, $Z_1Z_2^{-1}$ and $\hat S_p^1$ follow the dashed and
$\hat S_q^2$ follows the inherited curve.}
\end{figure}

With the beam splitter first, $X_1X_2$ and $Z_1Z_2^{-1}$
retain the input squeezing. With the beam splitter last, $X_1X_2$
and $\hat S_q^2$ do.

For independent qunaughts the expectations factorize, so
$|\langle\hat S_q^2\rangle|=|\langle P_+\rangle|^2=e^{-\pi\Delta^2}$
and $|\langle\hat S_p^1\rangle|=|\langle Q_+\rangle|^2$.
Putting the beam splitter first therefore gains about $3$~dB for
$\hat S_p^1$ ($10\log_{10}2$ for equal complementary magnitudes)
and transfers the input squeezing from $\hat S_q^2$ to $Z_1Z_2^{-1}$.

\endgroup

\raggedbottom

\section{Discussion}
\label{sec:conclusions}

We have shown that any GKP stabilizer state on $n$ modes can be prepared, in the
ideal-squeezing limit, with $n$ modular measurements instead of $2n$. The input is $n$ equally
squeezed vacua followed by a passive Gaussian network determined by the target lattice, and it
supplies half of the $2n$ stabilizer conditions (Theorem~\ref{thm:main}). This unifies the known
single-mode cases~\cite{gottesman_encoding_2001,hastrup_measurement-free_2021} and extends them to
any number of modes, whether the remaining conditions are imposed by modular measurements or by
qubit--oscillator pulse sequences (Sec.~\ref{sec:qubit}).
The choice of which generators to inherit and which to measure determines both the input
squeezing required and the modes to which each ancilla must couple.

The reduced protocol uses half as many GKP ancillae as a reference that measures all $2n$
generators. Before output loss, both protocols give identical outcome-averaged expectations
for the generators measured in common. For each inherited generator, the remaining measurements produce the same back-action
in both circuits. It therefore suffices to compare the expectation supplied by the Gaussian
input with the one set by direct measurement in the reference [Eq.~\eqref{eq:exactcrossover}].
At high squeezing, the reduced protocol gives the larger expectation when
$\Delta^2/\Delta_S^2<2\pi/\lVert\bm\beta_S\rVert^2$ to leading order. The longest inherited displacement sets
the threshold for matching the reference on all generators. For the square-code $\ket{0_L}$ prepared from a momentum-squeezed vacuum, matching the
reference requires about $3$~dB more input than ancilla squeezing. For the hexagonal-code
$\ket{+_L}$, the shorter inherited displacement allows a less squeezed input. At equal widths
the reduced protocol gains $1.03$~dB in this case. Output loss can reverse the ordering
(Figs.~\ref{fig:single} and~\ref{fig:bell}).

The Bell and GHZ examples show that the Gaussian input can establish the correlations
before the grids form. Each remaining measurement then couples an ancilla to a single mode.
With the product inputs considered here, collective measurements create the correlations
as the grids form. These two choices have different reference circuits. To compare them
directly, we fixed the output target for the Bell pair (Sec.~\ref{sec:bell}). With two
$12$~dB ancillae, reaching at least $10$~dB on all four generators requires $11.65$~dB
of squeezing per mode for the product input and $14.33$~dB for the entangled input.
The same back-action factor contributes a larger effective variance to the shorter
displacements inherited from the entangled input.

Displacement length and measurement weight play different roles in circuit design. The length
of an inherited displacement sets the threshold for matching the reference. The weight of a
measured generator counts the modes its ancilla must address. Even with the Gaussian input
fixed, a different choice of complementary generators can reduce this weight
(Sec.~\ref{sec:freedom}). The construction does not guarantee low-weight measurements for every code.
For larger codes, the challenge is to find a basis that meets the squeezing target
with the available interactions.

Gaussian squeezing can also replace qubit--oscillator pulse sequences. The construction
of Sec.~\ref{sec:qubit} uses $n$ sequences in place of the $2n$ sequences of the vacuum
reference. The pulses preserve the magnitudes of the inherited expectations
(Proposition~\ref{prop:nobackaction}). The complementary expectations depend on the input
and the pulse strengths, so equal numbers of rounds need not give equal output quality.
Both Bell circuits use two sequences. Applying the beam splitter before grid formation
preserves the input squeezing on both two-mode correlations. The qubit must then couple
to collective quadratures, increasing the single-mode pulse count from $4N$ to $6N$
for $N$ rounds per sequence.

In photonics, the reduced protocol halves the number of GKP ancillae that probabilistic
sources must deliver~\cite{larsen_integrated_2025}. This saving is relative to the reference
that measures every generator. Other preparations can use just as few non-Gaussian inputs.
For example, two qunaughts mixed on a balanced beam splitter also yield a Bell pair
(Appendix~\ref{app:standard}). In circuit QED and
trapped ions, the duration of the qubit--oscillator interactions and the time needed
to prepare the squeezed inputs also matter.

Our comparisons concern stabilizer expectations. The measurement model includes loss
only after preparation, and the pulse sequences assume ideal gates. Determining which
circuit gives the lowest logical error rate requires modelling loss and control errors
during preparation and specifying the subsequent error correction. Unequal input
squeezing and joint optimization of the generator basis and pulse parameters may
further reduce the resources required.

\begin{acknowledgments}
FA and MM acknowledge support by the French National Research Agency (ANR) through the Franco-German collaborative project Bosonic Lattice Codes (BoLaCo), ANR Grant No. ANR-24-CE92-0076. HCN thanks Alessandro Ciani for fruitful discussions.
\end{acknowledgments}

\section*{Code and data availability}
The code and data underlying the figures are available at
\href{https://github.com/hanoipho997/multimode-gkp-figures}{\texttt{github.com/hanoipho997/multimode-gkp-figures}}.
Appendix~\ref{app:numerics} describes the numerical methods.

\section*{AI Use Disclosure}
The first version of the main result, Theorem~\ref{thm:main}, was derived
without AI assistance, during HCN's master's thesis. AI tools were used
subsequently, and their use was substantive. MM's first analytical
calculations were performed with the assistance of Gemini (Google). HCN and MM
used ChatGPT (OpenAI) for analytical derivations and checks. FA used Claude
(Anthropic), through the Claude Code interface, to produce initial drafts of
several sections from the authors' notes, derivations, and numerical results,
to organize the literature, and to write and debug parts of the simulation and
plotting code. HCN used Claude (Anthropic) and OpenAI tools to revise and
condense the manuscript and to prepare and check the figure code. Various
versions of these tools were used over the course of 2026.

All analytical results were derived or re-derived and checked by the authors.
The figures were checked against the code and data in the public repository.
The Bell Monte Carlo comparison uses the archived estimates described in Appendix~\ref{app:numerics}. All text was reviewed and edited by the
authors against the cited sources. The authors take full responsibility for
the content of this paper.

\bibliographystyle{apsrev4-2}
\bibliography{references}

\appendix
\begingroup

\section{Preparation procedure}
\label{app:algorithm}
A target encoded stabilizer state is specified by the code generators and a
maximal commuting set of logical operators with chosen eigenvalues. Its
lattice has $\det A=1$. Since $\det A=(\prod_jd_j)^2$ and the $d_j$ are
positive integers, every $d_j=1$. Thus $\mathsf D=I$ and the canonical $M$ is symplectic.
No rescaling is needed in Eq.~\eqref{eq:tildeM}. The steps below prepare the chosen state.
\begin{enumerate}
\item Choose a rank-$2n$ basis for the target-state lattice and bring it to
Eq.~\eqref{eq:canonical}. Track the Weyl phases through each basis change,
writing the final generators as $e^{i\varphi_i}D(\bm\alpha_i)$, with
$\bm\alpha_i^{\!\top}$ the rows of $M$. Choose $\bm c$ satisfying
$2\pi MJ\bm c=\bm\varphi\pmod{2\pi}$ and prepare the unphased generators
in the following steps. Among admissible bases, measured generators acting
on fewer modes require fewer ancilla--data couplings.
\item Orthonormalize the inherited vectors $\bm\xi_1,\ldots,\bm\xi_n$
to obtain $\bm w_1,\ldots,\bm w_n$, and construct the passive matrix $O$
of Eq.~\eqref{eq:passive}.
\item Prepare $n$ momentum-squeezed vacua of width $\Delta$ and apply the
Gaussian unitary $\hat U_G$ with $\hat U_G^\dagger\vx\hat U_G=O^{\!\top}\vx$. The resulting input is
$\ket{A^\Delta}$, with covariance given by Eq.~\eqref{eq:SigmaA}.
\item Measure the remaining generators using
$\hat Q_j=-\bm\eta_j^{\!\top}J\vx$,
$\hat P_j=\bm\xi_j^{\!\top}J\vx$, and $g_j=1$ in the circuit of
Sec.~\ref{sec:gadget}. Each measurement uses a GKP ancilla of peak width
$\Delta_S$ and the feedforward correction of Eq.~\eqref{eq:feedforward}.
After all $n$ measurements, apply $D(\bm c)$ to restore the target phases.
\end{enumerate}
The additional Gaussian transformation $\hat V_G$ in
Sec.~\ref{sec:freedom} can be applied before $\hat U_G$. It preserves the
ideal inherited conditions but changes the finite-energy covariance.
The Gaussian factor in Eq.~\eqref{eq:inherited} must then be evaluated with
that covariance instead of the equal-squeezing expression.

\section{Theta-function expressions for the measurement factors}
\label{app:theta}

The direct-measurement and back-action factors in
Eqs.~\eqref{eq:Mrfactor} and~\eqref{eq:Bellfactor} are obtained by inserting
the comb wavefunction of Eq.~\eqref{eq:sensor} into their defining integrals.
Each pair of peaks, indexed by $k,k'\in\Zbb$, contributes a Gaussian
integral. For the normalization, integration over the ancilla quadrature
leaves a factor proportional to
\[
\exp\!\left[-\pi\Delta_S^2(k^2+k'^2)
-\frac{\pi(k-k')^2}{2\Delta_S^2}\right].
\]
Summing over $k,k'$ gives $\theta(\bm0,\Omega)$ with the matrix in
Eq.~\eqref{eq:Omega2}. In the numerator, translating the wavefunction by
$rL$ or inserting $e^{i\ell Ls}$ changes the linear terms in the exponent
and adds a scalar Gaussian prefactor. These are the arguments and
prefactors displayed in Eqs.~\eqref{eq:Mrfactor} and~\eqref{eq:Bellfactor}.

The lossless stabilizer expectations in Sec.~\ref{sec:tradeoff} are products
of these factors and, for inherited generators, a Gaussian-input factor.
Combining independent sums into one theta function gives the form
\begin{equation}
\label{eq:master}
\overline{\langle\hat S\rangle}=e^{P(\Delta,\Delta_S)}
\frac{\theta(\bm z,\Omega)}{\theta(\bm0,\Omega)}.
\end{equation}
Here $P$ collects the scalar exponents, $\bm z$ collects the theta arguments,
and each independent ancilla factor contributes one copy of
$\Omega(\Delta_S)$ to the block-diagonal period matrix. Its size therefore
depends on the number of factors. Each two-dimensional block has positive
imaginary-part eigenvalues $\Delta_S^2$ and
$\Delta_S^2+\Delta_S^{-2}$, ensuring convergence for $\Delta_S>0$.

For a product of three ancilla factors, grouping the first lattice indices
before the second gives the six-dimensional matrix
\begin{equation}
\label{eq:Omega6}
\Omega_6=i\begin{pmatrix}
\big(\Delta_S^2+\tfrac1{2\Delta_S^2}\big)I_3 & -\tfrac1{2\Delta_S^2}I_3\\[3pt]
-\tfrac1{2\Delta_S^2}I_3 & \big(\Delta_S^2+\tfrac1{2\Delta_S^2}\big)I_3
\end{pmatrix},
\end{equation}
which couples index $j$ only to index $j+3$, each $2\times2$ block being exactly
$\Omega(\Delta_S)$. The genus-six theta therefore \emph{factorizes},
\begin{equation}
\label{eq:factorize}
\theta(\bm z,\Omega_6)=\prod_{j=1}^{3}
\theta\big((z_j,z_{j+3})^{\!\top},\Omega(\Delta_S)\big),
\end{equation}
so the six-dimensional sum can be evaluated as three two-dimensional sums.
For real $\bm z$ and $\Omega=iY$ with $Y$ positive definite, Poisson
summation expresses $\theta(\bm z,iY)$ as a positive sum of Gaussians
centered at integer vectors. Thus Eq.~\eqref{eq:Bellfactor} gives
$B_\ell>0$ for every finite $\Delta_S>0$.

\section{Output loss at fixed Gaussian input squeezing}
\label{app:fixedansatz}

Figure~\ref{fig:fixedansatz} complements the equal-width setting $\Delta=\Delta_S$ of
Fig.~\ref{fig:single}(a),(c) by fixing the Gaussian input squeezing and varying the ancilla
squeezing. Without loss, the inherited effective variance approaches
$\Deff^2=\Delta^2/2$, whereas the reference is independent of $\Delta$. Increasing the Gaussian input squeezing
therefore moves the crossover to higher ancilla squeezing, as predicted by
Eq.~\eqref{eq:exactcrossover}.

For the lossy curves set $t=\sqrt\tau$. Before applying the
vacuum prefactor in Eq.~\eqref{eq:lossmap}, evaluate
Eq.~\eqref{eq:inherited} with $\bm\beta_S$ replaced by
$t\bm\beta_S$ in the Gaussian factor, $\mathsf{M}_1$ by $\mathsf{M}_t$ and each $B_\ell$
by $B_{t\ell}$. Here both factors are given by their defining
integrals at real arguments. This follows by rescaling the displacement
in the overlap and phase integrals of Appendix~\ref{app:same}.
The conversion to effective squeezing uses the original displacement length.

The output-loss channel of Sec.~\ref{sec:loss} limits the attainable squeezing and can make
further improvements of the ancilla detrimental. For the parameters shown, it also enlarges the
region where the reduced protocol gives a larger magnitude of the inherited stabilizer expectation. The lossless
curves use the closed forms of Sec.~\ref{sec:examples}; lossy points are deterministic evaluations
of the outcome-averaged channel.

\begin{figure*}[ht!]
\centering
\includegraphics[width=\linewidth]{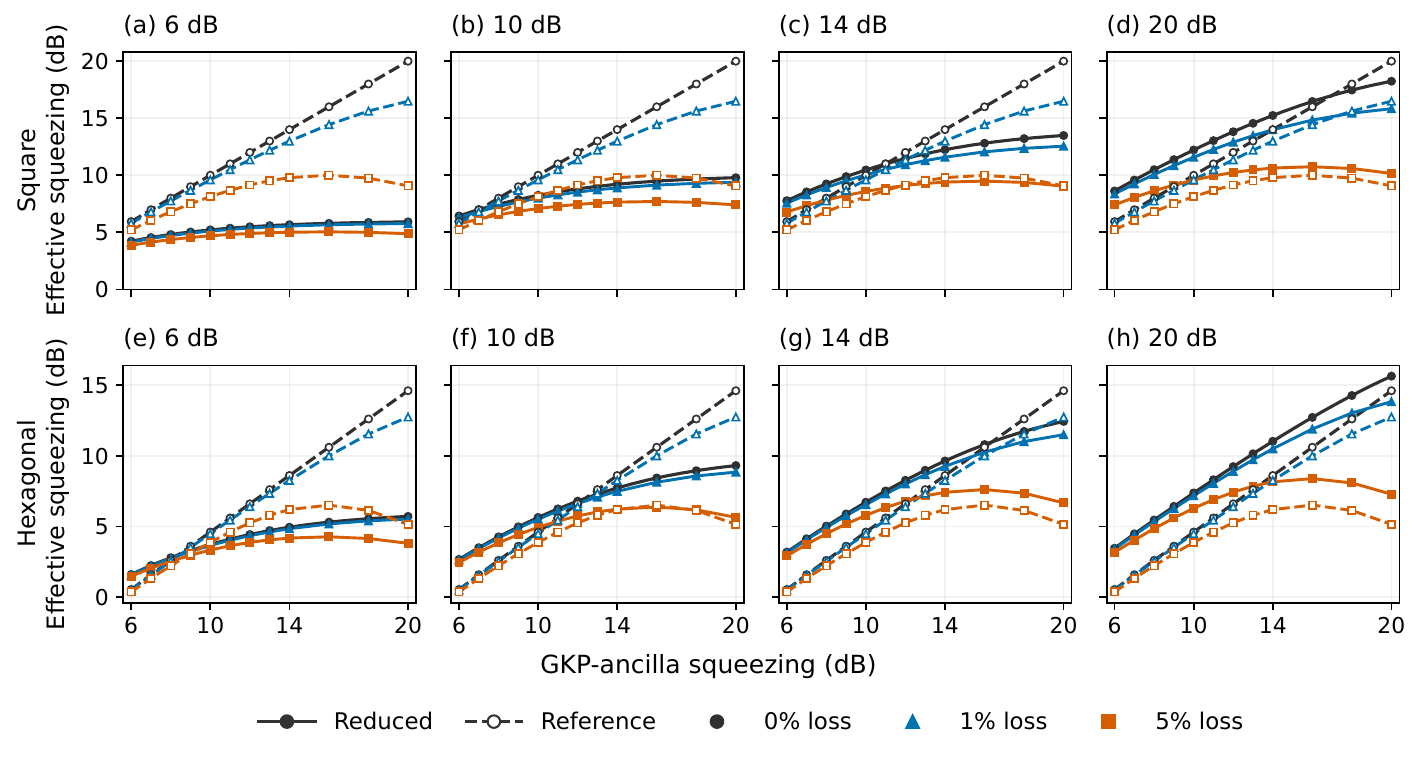}
\caption{\label{fig:fixedansatz}Output effective squeezing of the inherited
generator for square (top) and hexagonal (bottom) codes at fixed Gaussian
input squeezing. Panel headings give the input squeezing; the horizontal
axis varies the GKP-ancilla squeezing. The reference is independent of the
Gaussian input and repeats across columns. Lossless curves use the exact
analytical expressions; lines at $1\%$ and $5\%$ output loss connect
deterministic evaluations of the averaged channel.}
\end{figure*}

\section{Measurement rules for the two protocols}
\label{app:same}
\paragraph*{Measured stabilizers.}
Only the canonical pair $(\hat Q_j,\hat P_j)$ enters measurement $j$, so we can trace out the other modes. By linearity it suffices to take
$\ket{\psi}=\int dp\,\psi(p)\ket{p}_{P_j}$ on this pair and
$\ket{\varnothing_j}=\int ds\,\phi_j(s)\ket{s}_{p_{S_j}}$ on the ancilla.
With $[\hat Q_j,\hat P_j]=i$, the Fourier convention is
${}_{Q_j}\langle q|p\rangle_{P_j}=e^{iqp}/\sqrt{2\pi}$.
Since $\hat U_j=e^{-ig_j\hat Q_j\hat p_{S_j}}$ and $\hat Q_j$ generates translations of $\hat P_j$,
the coupling acts as
\begin{equation}
\psi(p)\phi_j(s)\;\longmapsto\;\psi(p+g_js)\,\phi_j(s).
\end{equation}
Projecting the ancilla onto $\bra{m}_{q_{S_j}}$ contributes $e^{ims}/\sqrt{2\pi}$ and integrates
over $s$, and the feedforward~\eqref{eq:feedforward} multiplies by $e^{i(m/g_j)p}$. Hence
\begin{equation}
\big[\hat K_j(m)\psi\big](p)
=\frac{e^{i m p/g_j}}{\sqrt{2\pi}}\int ds\,e^{ims}\phi_j(s)\,\psi(p+g_js).
\end{equation}
Substituting $s=(p'-p)/g_j$ this is
\begin{equation}
\big[\hat K_j(m)\psi\big](p)
=\frac{1}{g_j\sqrt{2\pi}}\int dp'\,e^{imp'/g_j}\,\phi_j\!\Big(\frac{p'-p}{g_j}\Big)\psi(p').
\end{equation}
The unnormalized outcome-averaged expectation of
$\hat S_j=e^{i\sqrt{2\pi}\,g_j\hat Q_j}$, which replaces the wavefunction argument $p$ by $p-\sqrt{2\pi}\,g_j$, is
\begin{equation}
\mathcal I=\int dm\int dp\;\big[\hat K_j\psi\big]^*(p)\,\big[\hat K_j\psi\big](p-\sqrt{2\pi}\,g_j).
\end{equation}
Inserting the expression above and performing the $m$ integral first gives
$2\pi g_j\,\delta(p'-p'')$, which collapses one of the two $p'$ integrals:
\begin{equation}
\mathcal I=\frac{1}{g_j}\int dp\int dp'\;
\phi_j^*\!\Big(\tfrac{p'-p}{g_j}\Big)\phi_j\!\Big(\tfrac{p'-p+\sqrt{2\pi}\,g_j}{g_j}\Big)|\psi(p')|^2 .
\end{equation}
The $p$ integral no longer involves $p'$; substituting $s=(p'-p)/g_j$ it factorizes completely,
\begin{equation}
\mathcal I=\Big[\int ds\;\phi_j^*(s)\phi_j\!\Big(s+\sqrt{2\pi}\Big)\Big]
\Big[\int dp'\,|\psi(p')|^2\Big].
\end{equation}
The same calculation with the identity in place of $\hat S_j$ gives the
normalization. The data factor $\int dp'\,|\psi(p')|^2$ cancels in the ratio,
leaving Eq.~\eqref{eq:same}. Thus the measured expectation depends only on
the ancilla, for either a vacuum or a Gaussian input.

This cancellation requires integration over all homodyne outcomes.
Conditioning on a selected subset generally retains input dependence.
A subsequent measurement can also change the expectation: its coupling
contributes $B_{\ell_{j,k}}$ when the symplectic product is nonzero, while
the specified feedforward commutes with the earlier stabilizer
[Eq.~\eqref{eq:ffcomm}]. Within the final $\bm\eta$ group, the measurement
quadratures and corrections commute, so the common measured expectations
are preserved in both protocols. The $\bm\xi$ expectations of the reduced
protocol instead depend on its Gaussian input and the later back-action,
as in Eq.~\eqref{eq:inherited}.

\paragraph*{Measured quadratures and feedforward generators.}
We use the division of Theorem~\ref{thm:main} into inherited and measured generators and specify the feedforward corrections explicitly. Although the target stabilizers commute as displacement operators, the quadratures in their exponents need not commute. Within each canonical group, those quadratures commute because their symplectic products vanish. Coupling back-action can therefore occur only between the two groups. For measurement $a$, $\hat Q_a$ is the data quadrature being measured and $\hat P_a$ generates the feedforward displacement. Set $L=\sqrt{2\pi}$ for the ancilla-comb spacing and choose

\begin{equation}
\label{eq:canonicalduals}
\begin{aligned}
\hat Q_a&=-\frac{\bm\eta_a^{\!\top}J\vx}{\sqrt{d_a}},
&\hat P_a&=\frac{\bm\xi_a^{\!\top}J\vx}{\sqrt{d_a}},\\
g_a&=\sqrt{d_a}.
\end{aligned}
\end{equation}
The measured stabilizer is $e^{iLg_a\hat Q_a}=e^{-iL\bm\eta_a^{\!\top}J\vx}$, and the modular period of $\hat Q_a$ is $L/g_a$. Lemma~\ref{lem:comm} gives
\begin{equation}
\label{eq:dualcommutators}
[\hat Q_a,\hat Q_b]=[\hat P_a,\hat P_b]=0,
\qquad
[\hat Q_a,\hat P_b]=i\delta_{ab}.
\end{equation}
The correction generated by $\hat P_a$ shifts its own measured quadrature $\hat Q_a$. For $a\ne b$, Eq.~\eqref{eq:dualcommutators} makes the couplings and corrections of measurements $a$ and $b$ commute. Their order therefore does not affect the output. In addition, the coefficient vectors of $\hat P_a$ and of the exponent of an inherited stabilizer $\hat S=e^{i\bm\beta_S^{\!\top}\vx}$ belong to the subspace $\mathcal V$ of squeezed quadrature directions. Every symplectic product within $\mathcal V$ vanishes, giving

\begin{equation}
\label{eq:ffcomm}
[\hat P_a,\bm\beta_S^{\!\top}\vx]=0.
\end{equation}
For each outcome, applying the correction leaves the conditional inherited expectation unchanged. Any change in that expectation arises from the coupling to the ancilla. For the generator measured directly, feedforward is instead essential to establish the chosen stabilizer phase.

\paragraph*{Groups that are not canonically paired.}
The GHZ generators in Eq.~\eqref{eq:ghzpairings} commute within
each group at the quadrature level, but the matrix of their symplectic
products, $H_{ia}=\bm\xi_i^{\!\top}J\bm\eta_a$, is not diagonal.
For two such complementary groups write
$u_i=-\bm\xi_i^{\!\top}J\vx$ and $v_a=-\bm\eta_a^{\!\top}J\vx$.
Since the rows form a basis, $H$ is invertible. With unit
couplings use the column vectors of quadratures
\[
(\hat{\bm Q},\hat{\bm P})=
\begin{cases}
(\bm v,-H^{-1}\bm u) & \text{measuring the $\bm\eta$ group},\\
(\bm u,(H^{-1})^{\!\top}\bm v) & \text{measuring the $\bm\xi$ group}.
\end{cases}
\]
Indeed $[u_i,v_a]=iH_{ia}$ gives Eq.~\eqref{eq:dualcommutators}
in both cases. In the first line each correction is generated by
a combination of the $u_i$, giving Eq.~\eqref{eq:ffcomm}.
Reversing the sign of a readout reverses its conjugate as well.
This gives the shifts of Fig.~\ref{fig:ghzgadgets} without changing
the measured generators to a different basis.

\paragraph*{Back-action.}
Circuit $a$ measures the stabilizer

\begin{equation}
\hat S_a=e^{i\bm\beta_a^{\!\top}\vx}=e^{iLg_a\hat Q_a}.
\end{equation}
For an inherited stabilizer $\hat S$, define the normalized symplectic product

\begin{equation}
\label{eq:ell}
\ell_{S,a}=\frac{\bm\beta_S^{\!\top}J\bm\beta_a}{2\pi}\in\Zbb .
\end{equation}
Here $\bm\beta_S$ and $\bm\beta_a$ are the coefficient vectors in the stabilizer exponents. Their quadrature combinations have commutator $2\pi i\ell_{S,a}$. A zero value means that the coupling preserves $\hat S$; a nonzero value determines its back-action through

\begin{equation}
\label{eq:backactionHeis}
\hat U_a^\dagger\hat S\hat U_a
=\hat S\,e^{i\ell_{S,a}L\hat p_{S_a}} .
\end{equation}
The coupling adds a phase determined by the ancilla momentum. For an ideal comb, $p_{S_a}=kL$ with integer $k$, this phase is unity because $L^2=2\pi$ and $\ell_{S,a}$ is an integer. Finite peak width gives deviations from these lattice values, so averaging the phase can reduce the stabilizer expectation. The specified feedforward commutes with $\hat S$. Combining these facts and averaging over the complete homodyne record gives
\begin{equation}
\label{eq:purebackchannel}
\mathcal E_a^\dagger(\hat S)
=\bra{\varnothing_a}\hat U_a^\dagger(\hat S\otimes I)\hat U_a\ket{\varnothing_a}
=B_{\ell_{S,a}}(\Delta_S)\hat S,
\end{equation}
where the exact back-action factor is the sensor characteristic function
\begin{align}
\label{eq:Bellfactor}
B_\ell(\Delta_S)
&=\frac{\int ds\,|\phi(s)|^2e^{i\ell Ls}}
        {\int ds\,|\phi(s)|^2}\notag\\
&=e^{-\pi\ell^2\Delta_S^2/2}
\frac{\theta\big((\ell/2,\ell/2)^{\!\top},\Omega\big)}
     {\theta(\bm0,\Omega)} .
\end{align}
The first line averages the ancilla-dependent phase over its momentum distribution. Inserting the comb wavefunction and evaluating the Gaussian integrals gives the theta-function expression in the second line; Appendix~\ref{app:theta} gives the reduction. In particular, $B_0=1$, so a coupling with zero symplectic product contributes no back-action.

\paragraph*{Direct-measurement factor.}
A measurement's own stabilizer expectation is determined by a different integral. Including feedforward and averaging over outcomes gives the overlap of the ancilla wavefunction with a translated copy, as in Eq.~\eqref{eq:same}. For a translation by $r\in\Zbb$ comb periods, the direct-measurement factor is

\begin{align}
\label{eq:Mrfactor}
\mathsf{M}_r(\Delta_S)
&=\frac{\int ds\,\phi^*(s)\phi(s+rL)}
        {\int ds\,|\phi(s)|^2}\notag\\
&=e^{-\pi r^2/(2\Delta_S^2)}
\frac{\theta\big(\tfrac{ir}{2\Delta_S^2}(1,-1)^{\!\top},\Omega\big)}
     {\theta(\bm0,\Omega)} .
\end{align}
The theta-function expression follows by the same Gaussian integration. The expectation established by a direct measurement is $\mathsf{M}_1$, Eq.~\eqref{eq:Hellfactor}. For a coupling with $|\ell|=1$, the symmetric ancilla comb gives $B_{-1}=B_1$, with

\begin{equation}
B_1=e^{-\pi\Delta_S^2/2}\,
\frac{\theta\big((\tfrac12,\tfrac12)^{\!\top},\Omega\big)}
     {\theta(\bm0,\Omega)} .
\end{equation}
For each fixed integer $r$, the two factors have the same leading dependence on $\Delta_S$ as $\Delta_S\to0$, $\mathsf{M}_r,\,B_r=e^{-\pi r^2\Delta_S^2/2}\big[1+O(e^{-\pi/(2\Delta_S^2)})\big]$, which generalizes Eq.~\eqref{eq:HGasympt}.

The two integrals probe different properties of the ancilla. The factor $B_\ell$ is a Fourier component of its momentum probability distribution, while $\mathsf{M}_r$ measures the overlap of its wavefunction with a copy shifted by $r$ comb periods. In the narrow-peak regime, the first mainly probes the peak width and the second the envelope. Both depend on the full wavefunction in the exact expressions. For the ancilla of Eq.~\eqref{eq:sensor}, the peak and envelope widths are fixed by the same parameter $\Delta_S$, giving the common leading behaviour in Eq.~\eqref{eq:HGasympt}.

\paragraph*{Expectations in the two protocols.}
The Gaussian input supplies an inherited stabilizer expectation, whereas a direct measurement establishes $\mathsf{M}_1$. Subsequent measurements multiply either expectation by the corresponding back-action factors $B_\ell$. Both $\mathsf{M}_r$ and $B_\ell$ depend on the GKP-ancilla width $\Delta_S$; the Gaussian-input contribution depends on $\Delta$. For an inherited generator, the initial expectation is given by Eq.~\eqref{eq:ansatzvalue}, and the specified feedforward corrections preserve it. With $a=1,\ldots,n$ indexing the measurements of the reduced protocol, this gives the first line of Eq.~\eqref{eq:inherited}.

For the first group of measurements in the reference protocol, the corresponding quadratures and strengths are

\begin{equation}
\begin{aligned}
\hat Q^{\xi}_a&=-\frac{\bm\xi_a^{\!\top}J\vx}{\sqrt{d_a}},
&\hat P^{\xi}_a&=-\frac{\bm\eta_a^{\!\top}J\vx}{\sqrt{d_a}},\\
g_a&=\sqrt{d_a}.
\end{aligned}
\end{equation}
These quadratures obey Eq.~\eqref{eq:dualcommutators}. Measurements within either group therefore preserve one another's stabilizer expectations. The corrections in the later $\bm\eta$ group also commute with every $\bm\xi$ stabilizer. Immediately after generator $\hat S_i$ is measured, its averaged expectation equals $\mathsf{M}_1$, independently of the preceding measurements. Each subsequent coupling contributes its factor $B_{\ell_{i,a}}$. Indexing the measurements in their application order, with $\ell_{i,a}$ given by Eq.~\eqref{eq:ell} for $\hat S=\hat S_i$, gives

\begin{equation}
\label{eq:referenceG}
\overline{\langle\hat S_i\rangle}_{\rm ref}
=\mathsf{M}_1(\Delta_S)\prod_{a>i}B_{\ell_{i,a}}(\Delta_S).
\end{equation}
Equations~\eqref{eq:inherited} and~\eqref{eq:referenceG} are the exact expressions used throughout
Sec.~\ref{sec:examples}.

For a product of generators within either group, the back-action is calculated from the combined coefficient vector. Its direct-measurement contribution includes the overlap factor $\mathsf{M}_r$ for each measured component, with $r$ set by that component's integer power. Proposition~\ref{prop:budget} concerns individual basis generators, for which the direct factor is $\mathsf{M}_1$.

\paragraph*{Order of the reference measurements.}
Keep the feedforward corrections fixed and measure each generator once.
For an inherited generator $i$ and a generator measured at step
$i$ of the reference, respectively, define

\begin{equation}
\label{eq:munu}
\nu(\hat S_i)=\sum_{a\in\mathcal A}\ell_{i,a}^2,
\qquad
\mu(\hat S_i)=1+\sum_{a>i}\ell_{i,a}^2 .
\end{equation}
Here $\mathcal A$ indexes the common measurements. The leading term from $B_\ell$ is proportional to $\ell^2$. The $1$ in $\mu$ represents the direct measurement. The remaining terms account for later couplings, each weighted by the square of its symplectic product. The coefficient $\nu$ contains only the couplings applied after preparing the Gaussian input. When every nonzero symplectic product is $\pm1$, as in Sec.~\ref{sec:examples}, these coefficients count the factors in the exact expressions:

\begin{equation}
\label{eq:exactpair}
\overline{\langle\hat S_i\rangle}_{\rm inh}
=e^{-\lVert\bm\beta_i\rVert^2\Delta^2/4}B_1^\nu,
\qquad
\overline{\langle\hat S_i\rangle}_{\rm ref}=\mathsf{M}_1B_1^{\mu-1}.
\end{equation}
For the reference order of Sec.~\ref{sec:reference}, each inherited generator has the same later back-action factors in both circuits, giving $\mu=\nu+1$, the coefficient in Eq.~\eqref{eq:budget}. For $N$ generators measured once each, summing Eq.~\eqref{eq:munu} gives

\begin{equation}
\label{eq:musum}
\sum_i\mu_i=N+\sum_{i<j}\ell_{ij}^2 .
\end{equation}
Each unordered pair appears once in this sum. Reversing the order of two measurements changes which generator receives their back-action contribution, but leaves the sum of the coefficients unchanged; choosing a different generator basis can change it. This identity does not imply equal output states or an invariant total effective variance: the effective variance of each generator also depends on its norm.

\begin{proof}[Proof of Proposition~\ref{prop:budget}]
The generators $\hat S_a$ are measured last in both circuits, with the same ancillae, couplings and corrections. By Eq.~\eqref{eq:same}, each has expectation $\mathsf{M}_1$ immediately after its measurement, and the later measurements of the same group preserve it [Eq.~\eqref{eq:dualcommutators}]. For the inherited generator, the reduced protocol starts from the Gaussian-input value of Eq.~\eqref{eq:ansatzvalue}. The reference measures the inherited group first, so Eq.~\eqref{eq:referenceG} starts from $\mathsf{M}_1$, and the other inherited measurements do not disturb it. In both circuits each of the $n$ later couplings then contributes $B_{\ell_{S,a}}$ by Eq.~\eqref{eq:purebackchannel}, and the corrections preserve $\hat S$ by Eq.~\eqref{eq:ffcomm}. This gives Eq.~\eqref{eq:inherited}. For the leading order, apply Eq.~\eqref{eq:HGasympt} and its analogue for $B_\ell$ to each factor. Each $B_\ell$ contributes $\ell^2\pi\Delta_S^2$ to minus twice the logarithm of the expectation, and $\mathsf{M}_1$ contributes $\pi\Delta_S^2$, to the stated order. Thus

\begin{equation*}
\begin{aligned}
-2\ln\overline{\langle\hat S\rangle}_{\rm red}
&=\tfrac12\lVert\bm\beta_S\rVert^2\Delta^2+\nu\pi\Delta_S^2,\\
-2\ln\overline{\langle\hat S\rangle}_{\rm ref}&=(\nu+1)\pi\Delta_S^2,
\end{aligned}
\end{equation*}
which on dividing by $\lVert\bm\beta_S\rVert^2$ are Eq.~\eqref{eq:budget}. Requiring the first to be
smaller than the second gives Eq.~\eqref{eq:crossover}.
\end{proof}

\paragraph*{Bound on the gain.}
Every inherited generator has $\nu\ge1$. The symplectic products are integers: writing $\bm\beta=\sqrt{2\pi}\,J\bm\alpha$, one has $\ell_{S,a}=\bm\alpha_S^{\!\top}J\bm\alpha_a$, an entry of the integer symplectic Gram matrix $A$ of Sec.~\ref{sec:gkp}. The coefficient vector $\bm\beta_S$ lies in the Lagrangian subspace $\mathcal V$, so it is symplectically orthogonal to every inherited generator. If every $\ell_{S,a}$ vanished, it would also be symplectically orthogonal to the $n$ measured generators, hence to all $2n$ lattice generators, which span $\Rbb^{2n}$. Since $J$ is invertible, this would force $\bm\beta_S=0$. Some $\ell_{S,a}$ is therefore a nonzero integer, and $\nu\ge1$. Because $\Delta^2\ge0$, Eq.~\eqref{eq:budget} then gives $\Deff^2[\hat S]_{\rm ref}/\Deff^2[\hat S]_{\rm red}\le(\nu+1)/\nu\le2$. At leading order and equal ancilla width, the reduced protocol therefore improves the effective squeezing of an inherited generator by at most $10\log_{10}2\simeq3.01$~dB; this value is approached as $\Delta\to0$ when $\nu=1$.

\section{Bell preparation from two qunaughts}
\label{app:standard}

A direct alternative to the measurement protocols is to combine two qunaught combs of
Eq.~\eqref{eq:sensor} on a balanced beam splitter. Figure~\ref{fig:bellall} compares this preparation
with the reduced and reference measurement protocols on all four Bell generators, including the
uniform output loss of Sec.~\ref{sec:loss}. Here the qunaughts are supplied as input resources;
Sec.~\ref{sec:qubit} instead constructs them using finite qubit--oscillator pulse sequences.

At high squeezing, the direct preparation gives approximately equal effective squeezing on the four
displayed generators, whereas the measurement protocols distribute their imperfections unevenly
between local and two-mode generators. The small residual anisotropy of the direct preparation arises
from the difference between the ancilla overlap $\mathsf{M}_1$ and back-action factor $B_1$. The direct preparation and the reduced measurement protocol both use two qunaughts, while the
reference uses four; their Gaussian inputs, couplings and measurements differ. A comparison of
stabilizer squeezing therefore does not by itself rank their preparation costs.

\begin{figure*}[!htbp]
\centering
\includegraphics[width=\linewidth]{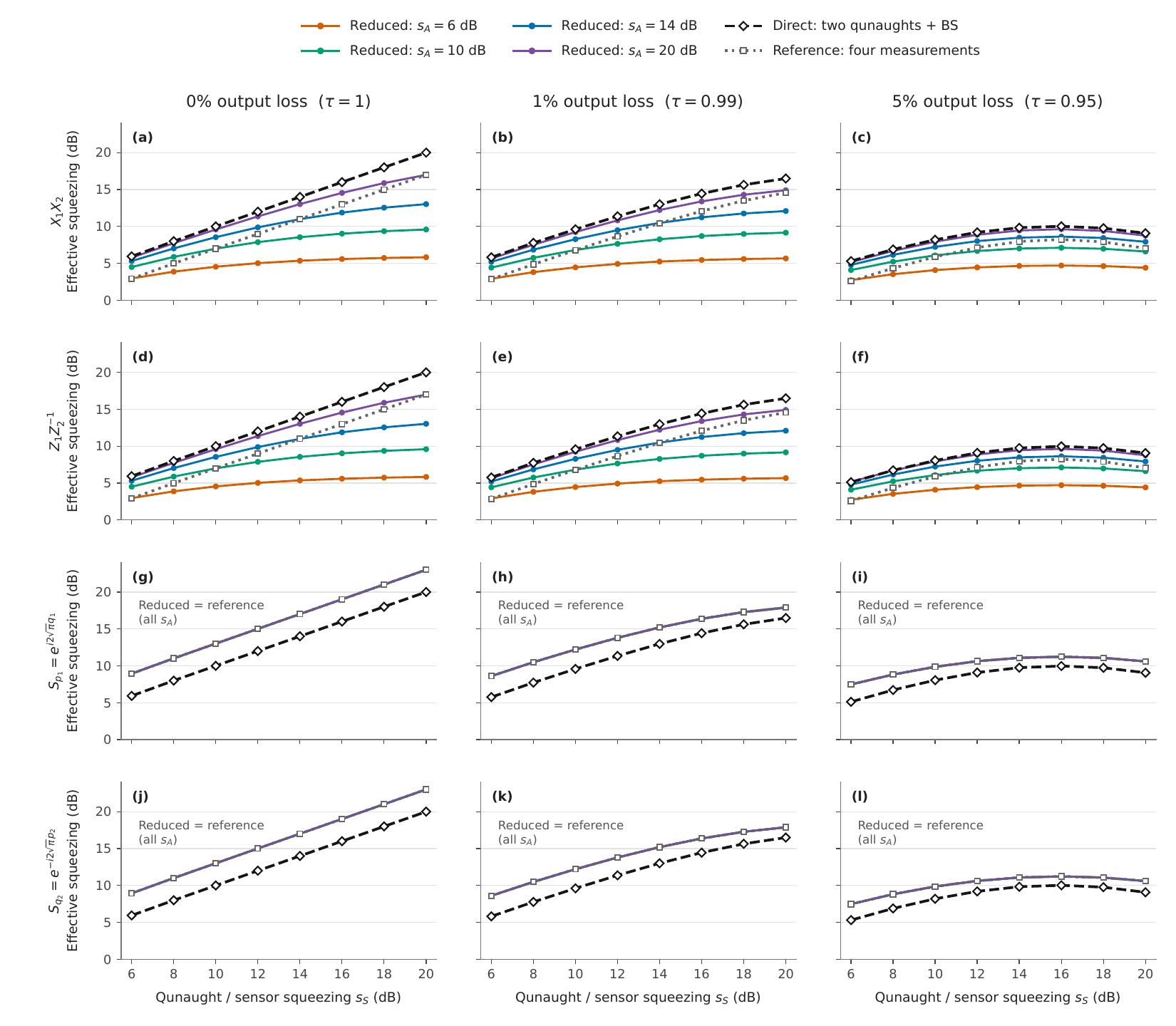}
\caption{\label{fig:bellall}Bell-state effective squeezing for the
reduced and reference measurement protocols and for two qunaughts combined
on a balanced beam splitter. Rows show the four generators; columns show
$0$, $1$, and $5\%$ output loss. The reduced protocol uses Gaussian input
squeezing of $6$, $10$, $14$, or $20$~dB. Points are deterministic channel
evaluations, connected to guide the eye. The plotted reduced and reference
curves overlap for the local generators in panels (g)--(l).}
\end{figure*}

\section{Numerical methods}
\label{app:numerics}

Figure~\ref{fig:bellmc} extends the lossless Bell comparison to all eight Gaussian input squeezing levels and
compares the exact expressions with Monte Carlo estimates. Sampling homodyne outcomes and
applying feedforward on each trajectory checks the stabilizer expectations independently of the
deterministic outcome average.

\begin{figure*}[ht!]
\centering
\includegraphics[width=\linewidth]{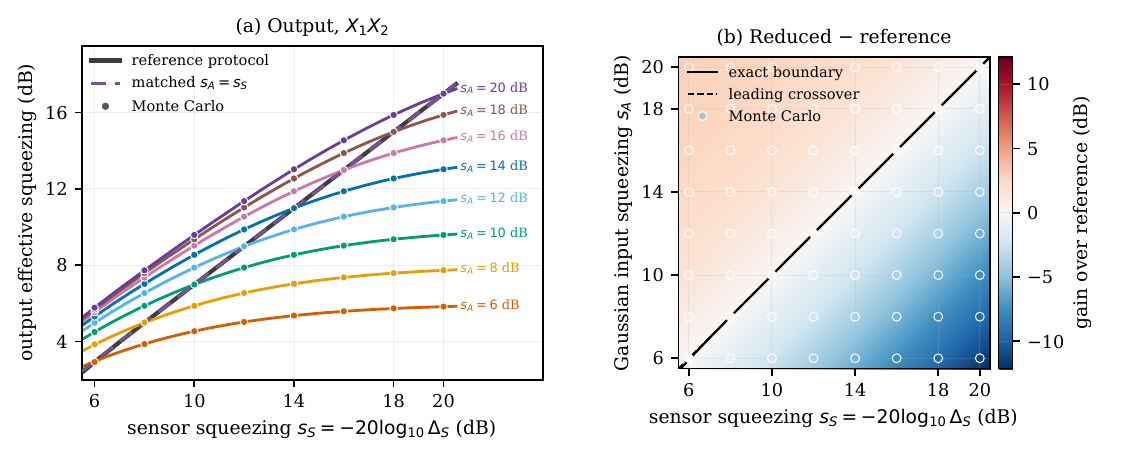}
\caption{\label{fig:bellmc}Lossless Bell preparation, evaluated through
$X_1X_2$. (a) Output effective squeezing for fixed Gaussian inputs and the
matched-width case $\Delta=\Delta_S$. (b) Squeezing difference, reduced
minus reference, as a function of the input and ancilla squeezing. The solid boundary is
Eq.~\eqref{eq:exactcrossover}; the dashed diagonal is its leading limit.
Points are Monte Carlo estimates from 512 trajectories per parameter point.
Their pointwise $95\%$ confidence intervals are plotted but are smaller than
the markers.}
\end{figure*}

The measurement-based curves are computed from the outcome-averaged
characteristic function using Gaussian integrals and converged ancilla-comb
sums~\cite{bourassa_fast_2021}. We apply output loss with Eq.~\eqref{eq:lossmap} and convert the
expectations to effective squeezing with Eq.~\eqref{eq:effsq}.
Figure~\ref{fig:bellmc} checks the lossless Bell expressions independently
using 512 homodyne trajectories with feedforward per parameter point and
pointwise $95\%$ confidence intervals. The code repository recomputes the theoretical
curves and uses the stored means and pointwise intervals for the
$8\times8$ grid. It evaluates the single-mode pulse sequences on a
Fourier grid and checks the stored Bell contrasts by propagating the
qubit amplitudes in the corresponding canonical coordinates.

The qubit calculations are described in Appendix~\ref{app:qubitchecks}.

\section{Pulse parameters and evaluation of qubit-assisted preparation}
\label{app:qubitchecks}

The single-mode calculations start from
$S(-r)\ket{\mathrm{vac}}\ket{0}_a$ and use
$(\hat Q,\hat P)=(-\phat,\qhat)$ in Eq.~\eqref{eq:qubit-ladder}.
The displacement and disentangling pulse strengths are those of
Ref.~\cite{hastrup_measurement-free_2021}:
\begin{align}
v_k&=\begin{cases}
-\sqrt\pi\,2^{N-1},&k=1,\\
\sqrt\pi\,2^{N-k},&k>1,
\end{cases}\nonumber\\
w_k&=\begin{cases}
-\dfrac{\sqrt\pi}{4}\,2^{-(N-k)},&k<N,\\[2pt]
\dfrac{\sqrt\pi}{4},&k=N.
\end{cases}
\label{eq:qubit-vw}
\end{align}
We set $u_1=0$. For Fig.~\ref{fig:qubit}, the remaining pulse strengths maximize
$|\langle\hat S_p\rangle|$ for an infinitely squeezed input.
In that limit the $2^N$ peaks have amplitudes $c_j/\sqrt2$, and
\begin{equation}
C_N(\bm u)=\frac12\left|\sum_{j=1}^{2^N-1}c_j^*c_{j+1}\right|
\label{eq:qubit-envelope-objective}
\end{equation}
is their nearest-neighbor overlap. We obtain the amplitudes from the
peak-splitting recursion of Ref.~\cite{hastrup_measurement-free_2021}
and optimize $C_N$ with $v_k,w_k$ fixed.
Table~\ref{tab:qubitangles} specifies the resulting sequences; each is
held fixed as the input squeezing varies.

\begin{table}[t]
\caption{Pulse strengths for the squeezing-optimized single-mode curves
in Fig.~\ref{fig:qubit}. Here $u_1=0$; entries are rounded for display.}
\label{tab:qubitangles}
\centering
\begin{tabular}{c r r r}
\hline\hline
$N$ & $u_2$ & $u_3$ & $u_4$\\
\hline
1 & --- & --- & ---\\
2 & 0.06539629 & --- & ---\\
3 & 0.04032715 & 0.02554427 & ---\\
4 & 0.02423027 & 0.01504844 & 0.00806685\\
\hline\hline
\end{tabular}
\end{table}

\begin{figure}[t]
\centering
\includegraphics[width=\linewidth]{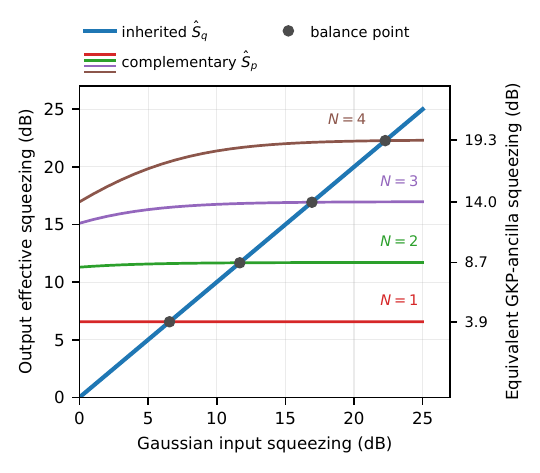}
\caption{\label{fig:qubit}Single-mode output effective squeezing for
pulse sequences with the fixed strengths in Table~\ref{tab:qubitangles}.
Dots mark equal inherited and complementary squeezing. The right axis gives
the GKP-ancilla squeezing with the same expectation magnitude as each
asymptotic plateau, obtained from $\mathsf{M}_1(\Delta_S)=C_N$ on
$0<\Delta_S\le1$.}
\end{figure}

At finite squeezing we propagate the joint oscillator--qubit state as a
coherent sum of displaced Gaussian wave packets, retain their phases,
and evaluate their overlaps analytically. Tracing out the qubit includes
the residual spin--motion entanglement. The figure code computes the single-mode curves by Fourier-grid
propagation. It checks the Bell data using the reduced Gaussian
state of each canonical pair and propagating its qubit amplitudes
on a grid.
At fixed $N$, the complementary expectation magnitudes in Fig.~\ref{fig:qubit} approach
$C_N$ as the input squeezing increases.
For $N=1$, Eq.~\eqref{eq:qubit-one-round-channel} gives the exact expectation
magnitude $C_1(\Delta)=(1-e^{-4\pi/\Delta^2})/2$ for the complementary stabilizer.
Its input dependence is exponentially small, explaining the nearly flat
one-round curve; it is not exactly input-independent.
The equivalent GKP-ancilla squeezing in Fig.~\ref{fig:qubit} matches
expectation magnitudes, not preparation costs.

For the Bell circuits we retain the correlations of the two-mode Gaussian
input in the canonical coordinates. The qubit is traced out after each pulse sequence and reset before the second.
Figure~\ref{fig:bell-qubit-squeezing} uses
$\bm u=(0,0.045)$ for $N=2$ and
$\bm u=(0,0.053,0.033)$ for $N=3$, with
Eq.~\eqref{eq:qubit-vw}. These are the effective-shift-error choices in
Supplementary Table~I of Ref.~\cite{hastrup_measurement-free_2021};
the optimized strengths of Table~\ref{tab:qubitangles} are not used here.

For each canonical pair, the inherited generator is
$\hat S_j^{\mathrm{inh}}=e^{i\sqrt\pi\hat Q_j}$.
The pulse sequence changes its sign as in Eq.~\eqref{eq:qubit-harmonics};
the final displacement corrects that sign. Its magnitude and effective
squeezing are
\begin{equation}
|\langle\hat S_j^{\mathrm{inh}}\rangle|
=e^{-\pi\Delta^2/2},\qquad
\Deff^2[\hat S_j^{\mathrm{inh}}]=\tfrac12\Delta^2.
\label{eq:qubit-bell-inherited}
\end{equation}
Fixed displacements by
$(0,0,0,-\sqrt\pi)$ with the beam splitter on the grid states and by
$(0,-\sqrt\pi,-\sqrt\pi,0)$ with the beam splitter on the squeezed inputs, in
$(q_1,q_2,p_1,p_2)$ order, remove these signs, so both circuits target the same ideal state
$\ket{\Phi^+_L}$.

\section{GHZ circuit implementation}
\label{app:ghzcircuits}
\begingroup
Figure~\ref{fig:ghzcircuits} summarizes the four GHZ preparations compared in Sec.~\ref{sec:ghz}:
each reduced protocol uses three GKP ancillae and each reference six, and each reference first measures
the generators that the corresponding Gaussian input supplies.

\begin{figure*}[!t]
\centering
\includegraphics[width=\linewidth]{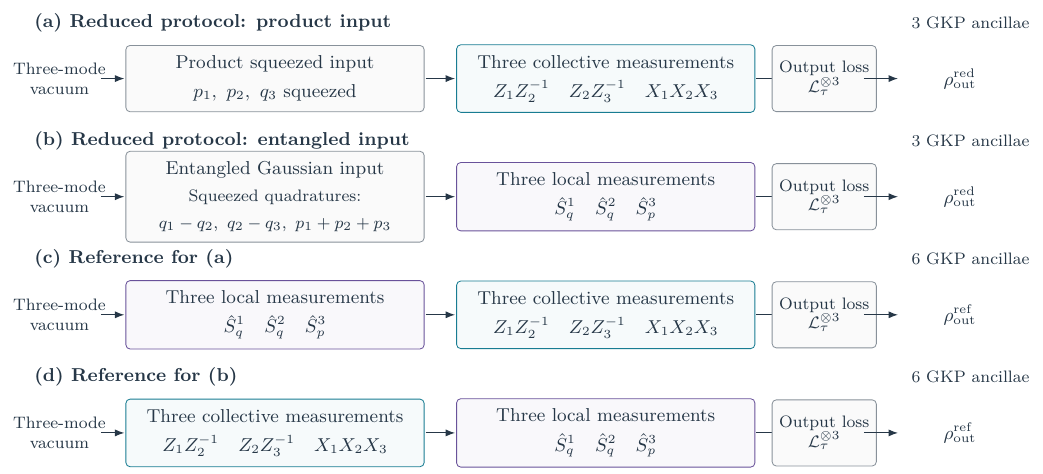}
\caption{\label{fig:ghzcircuits}GHZ preparation with three or six GKP ancillae.
(a) The reduced protocol with the product input measures the collective generators.
(b) The reduced protocol with the entangled input measures the local generators.
(c),(d) Each reference starts from vacuum, measures the generators supplied by its
reduced protocol's input, and then performs the same three measurements as that
reduced protocol. Each measurement includes one fresh GKP ancilla, homodyne detection,
and feedforward. Uniform output loss of transmissivity $\tau$ follows preparation.
The individual measurement circuits are given in Fig.~\ref{fig:ghzgadgets}.}
\end{figure*}

The entangled input starts from vacua squeezed in $q_1,q_2,p_3$. A beam splitter on modes
2 and 3 with angle $-\arctan\sqrt2$, followed by one on modes 1 and 2 with angle
$-\pi/4$, gives the covariance in Sec.~\ref{sec:ghz}. The rotation convention is
$(q_i,q_j)\mapsto(q_i\cos\theta-q_j\sin\theta,\,q_i\sin\theta+q_j\cos\theta)$,
with the same transformation for the momenta.

The momentum-comb ancilla is the state $\ket{\varnothing}$ defined by
Eq.~\eqref{eq:sensor}. Circuits that measure the ancilla momentum use its
Fourier-rotated state. A SUM gate transforms $q_t\mapsto q_t+gq_c$ and
$p_c\mapsto p_c-gp_t$, leaving $q_c,p_t$ unchanged.
Figure~\ref{fig:ghzgadgets} gives the readouts in terms of the initial quadratures
and the feedforward shifts for the unwrapped outcome $m$; unlisted shifts vanish.
Each correction is a product of single-mode displacements.

\begin{figure*}[!t]
\centering
\includegraphics[width=0.93\linewidth]{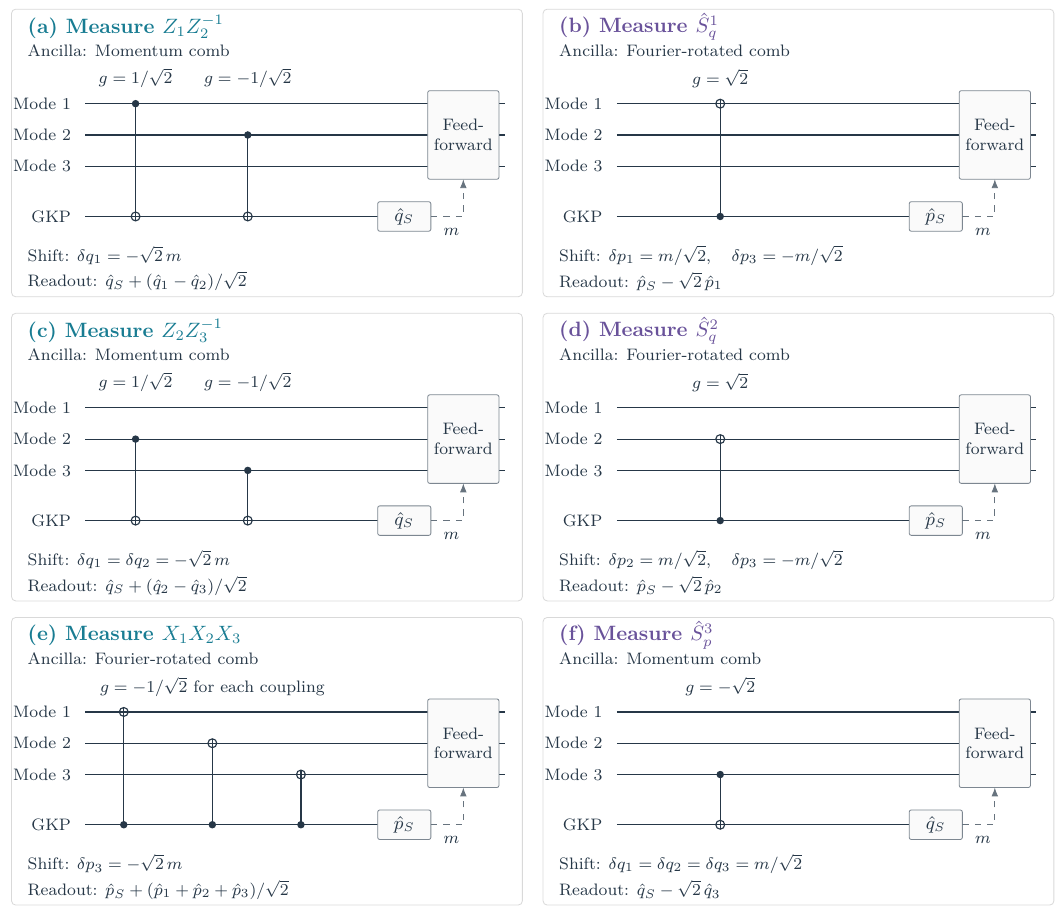}
\caption{\label{fig:ghzgadgets}Modular measurements for GHZ preparation.
(a),(c),(e) Collective measurements used by the reduced protocol with the product input.
(b),(d),(f) Local ancilla couplings used by the reduced protocol with the entangled input.
Both references use all six circuits. Filled dots and open plus signs denote
the control and target of a SUM gate; the label gives its strength.
Ancilla boxes denote homodyne readout of the indicated quadrature; dashed arrows
carry its outcome to the feedforward correction.
Each panel states the ancilla orientation, measured quadrature, and data displacement.}
\end{figure*}
\endgroup

\endgroup

\end{document}